\documentclass[aps,prd,reprint,superscriptaddress,nofootinbib,floatfix]{revtex4-2}
\usepackage{amsmath,amssymb,graphicx,booktabs,xcolor}
\usepackage[colorlinks=true,linkcolor=blue!50!black,citecolor=blue!50!black,urlcolor=blue!50!black]{hyperref}
\usepackage[normalem]{ulem}
\newcommand{\kd}{\dot\kappa}
\newcommand{\sg}{\sigma_\gamma}
\newcommand{\snu}{\sigma_\nu}
\newcommand{\dd}{\mathrm{d}}
\newcommand{\ii}{\mathrm{i}}
\newcommand{\taup}{\tau'}
\newcommand{\K}{\mathcal{K}}
\newcommand{\A}{\mathcal{A}}

\newcommand{\comment}[1]{}
\begin{document}

\title{Cosmological perturbations with integral equations:\\ an efficient method for photons, massless neutrinos and massive neutrinos}

\author{Nanoom Lee}
\email{nanoom.lee@jhu.edu}
\affiliation{William H. Miller III Department of Physics \& Astronomy, Johns Hopkins University, Baltimore, Maryland 21218, USA}
\author{Marc Kamionkowski}
\email{kamion@jhu.edu}
\affiliation{William H. Miller III Department of Physics \& Astronomy, Johns Hopkins University, Baltimore, Maryland 21218, USA}

\begin{abstract}
We present an efficient and numerically robust method to evolve linear cosmological perturbations where the Boltzmann hierarchies for photons and neutrinos (massless and massive) are replaced with integral equations that are advanced in time together with the differential equations for the rest of the system (cold dark matter, baryons, and metric perturbations). In these integral equations, each quantity is an integral of its sources over the past, weighted by a kernel that depends on both the present and the earlier time. The central insight is that if this kernel is separable, advancing the system through $N$ timesteps scales as $N$, rather than $N^2$. Although the kernels are not separable, they can be very well approximated as sums of separable functions, allowing the evolution of the {\it entire} system to be advanced through $N$ timesteps with $\mathcal{O}(N)$ computational effort. A small-scale approximation for photons and neutrinos further reduces the cost at late times, and we also present a quasi-steady-state approximation for photons that allows the calculations to be pushed to much higher $k$ with only incremental additional computational cost. The method is consistent with the highest-precision results from the traditional Boltzmann hierarchy and free from truncation errors. It offers an alternative route to high-precision predictions at lower cost, for $\Lambda$CDM and beyond. We implement the method in \texttt{CLASSIER v2}, designed to be compatible with {\tt CLASS}-based analysis workflows.
\end{abstract}

\maketitle

\section{Introduction}
\label{sec:intro}

Cosmological-perturbation codes \cite{Sunyaev:1970bma,Peebles:1970ag,Silk:1967aha,Bond:1984fp,Bond:1987ub,Wilson:1981yi,Vittorio:1984aaz,Ma:1995ey,Seljak:1996is} evolve the perturbed phase-space distributions of photons, neutrinos and other non-cold relics to provide predictions for the cosmic microwave background (CMB) power spectra and for the power spectra of matter perturbations in the later Universe.  The speed and accuracy of the current state-of-the-art codes---{\tt CLASS} \cite{Lesgourgues:2011re,Blas:2011rf}  and {\tt CAMB} \cite{Lewis:1999bs,Lewis:2026mif} (as well as the recombination calculations they rely upon \cite{Peebles:1968ja,Zeldovich:1969en,Seager:1999bc,Seager:1999km,Ali-Haimoud:2010hou,Ali-Haimoud:2010dx,Chluba:2010ca,Lee:2020obi}) are remarkably fast, robust, and general, given the complexity of the calculation.  Their importance cannot be overstated:  they are essential in the interpretation of virtually all cosmological observables.

Given the indispensability of these calculations, it is worthwhile to explore ways to improve the speed and precision of the calculations, and extend to a broader array of cosmological models.  The primary bottleneck in these calculations involves the evolution of the phase-space distributions of photons, massless neutrinos, and massive neutrinos (and perhaps other warm relics).  These distributions are typically described in terms of an infinite set of multipole moments that are evolved through an infinite set of coupled ordinary differential equations (ODEs), the famous (or infamous?) ``Boltzmann hierarchy.'' In practice, current codes rely on truncation of the hierarchy and approximations at late times, where the hierarchy is expensive. For photons, a radiation-streaming approximation (RSA) replaces the hierarchy after recombination~\cite{Blas:2011rf}. For massless neutrinos, the hierarchy is replaced by an ultrarelativistic-fluid approximation (UFA) once the mode is well inside the horizon, and by the RSA after recombination~\cite{Blas:2011rf}. An extension of the UFA is used for massive neutrinos~\cite{Lesgourgues:2011rh}. This latter approximation is particularly important given that massive neutrinos require a separate Boltzmann hierarchy for each momentum bin.

The approach nevertheless has limitations. The truncation of the hierarchy reflects power back to low multipoles, and the approximations are only as good as the more precise numerical results to which they are calibrated.  They cannot be used to go to higher precision, cosmological-parameter ranges or wavenumbers $k$ beyond those in the set of calibration runs.  Non-cold relics beyond $\Lambda$CDM are harder to treat if their unperturbed phase-space distribution is not thermal (as for sterile-neutrino models \cite{Dodelson:1993je,Shi:1998km,Acero:2008rh,Abazajian:2017tcc,Boyarsky:2018tvu,Vogel:2025aut,Kasai:2025sns}) or if it changes with time (as for decaying-dark-matter models \cite{Aoyama:2014tga,FrancoAbellan:2020xnr,Clark:2020miy,Lee:2026ddm}).

It has long been understood that the Boltzmann hierarchy can be replaced by integral equations (for tensor perturbations \cite{Weinberg:2003ur,Baskaran:2006vk,Flauger:2007es,Pritchard:2004qp} and for scalar perturbations \cite{Weinberg:2006ac,Kamionkowski:2021njk}).  We recently \cite{Lee:2025classier,Lee:2025ssa} used this idea to replace the costly massive neutrino hierarchies with their integral-equation equivalents.  The integral equations for these collisionless species reduce to convolutions that can be rapidly evaluated \cite{Ji:2022iji} with non-uniform FFTs \cite{Barnett:2019finufft,Barnett:2020aliasing}.  This solution requires, however, that the convolution is iterated with numerical solution to the equations for the rest of the system.  Even so, the calculation allows for improvements in speed and numerical stability relative to a Boltzmann calculation of the equivalent precision.

In this work, we present a new approach where {\it all} photon and neutrino (massless and massive) perturbations are evolved simultaneously through explicit solution of the integral equations.  The central insight is that although the kernels in the integral equations are not separable, they can be well approximated by sums of separable functions.  If a kernel is separable, then the solution can be advanced from one time step to the next with a running sum and a multiplication, and the cost becomes linear, rather than quadratic, in the number of time steps.  As we will show, this algorithm allows for very efficient numerical evolution of the {\it entire} system without iteration (as suggested in Ref.~\cite{Kamionkowski:2021njk}) and without FFTs.  Numerical issues associated with reflection from a truncated Boltzmann hierarchy are circumvented, and the integral-equation stepper separates rapid oscillations that the traditional approach struggles with.  We also extend the small-scale approximation (SSA) of Ref.~\cite{Lee:2025ssa} to photons and neutrinos to provide further computational economy, and we develop a quasi-steady-state approximation for the pre-decoupling evolution of photons that allows the calculations to be extended to much higher wavenumbers $k$ with little additional computational cost.

We implement the method in \texttt{CLASSIER v2}\footnote{\href{https://github.com/nanoomlee/CLASSIER}{github.com/nanoomlee/CLASSIER}}, a new version of \texttt{CLASSIER}\footnote{We keep CLASSIER v1 available at \href{https://github.com/nanoomlee/CLASSIER/tree/CLASSIER-v1}{github.com\allowbreak/nanoomlee\allowbreak/CLASSIER\allowbreak/tree\allowbreak/CLASSIER-v1}}~\cite{Lee:2025classier}, based on \texttt{CLASS~v3.4.5}~\cite{Lesgourgues:2011re,Blas:2011rf}. We keep the structure and interface of \texttt{CLASS}, so that the code can be used in the many analysis workflows built around it. For each mode, the integral equations follow a converged hierarchy closely, without truncation error, and the cost per mode grows only slowly with $k$. With the default settings of both codes, \texttt{CLASSIER v2} is about an order of magnitude more accurate than \texttt{CLASS} in the CMB spectra and the matter power spectrum, at about 1.6 times the run time for a run that computes both, up to $\ell=6500$ and $k=100\,{\rm Mpc}^{-1}$. With the high-precision settings of \texttt{CLASS}, the two codes are comparably accurate and \texttt{CLASSIER v2} is ten times faster. The run time for the matter power spectrum hardly grows with the largest wavenumber, so that \texttt{CLASSIER v2} is faster than \texttt{CLASS} with its default settings for $k_{\max}\gtrsim60\,{\rm Mpc}^{-1}$, and at all $k_{\max}$ when high precision is required. The integral equations complement the standard approach, and they are advantageous when high precision or large wavenumbers are needed.

Before proceeding, though, we note that this work differs from, but is complementary to, the proliferation of efforts to solve Boltzmann equations with GPUs and/or to be auto-differentiable \cite{Hahn:2023nvb,Sletmoen:2025fro,Zhou:2026eit,Storchi:2025who,BoltJL_v0_0_1_alpha2} and those to emulate Boltzmann codes \cite{SpurioMancini:2021ppk,Nygaard:2022wri,Bolliet:2023sst,Piras:2023aub,Jense:2024llt,Gunther:2023xhh,Gunther:2025xrq,Bonici:2023xjk,Bartlett:2023cyr,Sui:2024wob,Bartlett:2025wwj}.  Clearly, those efforts, built upon solutions to the Boltzmann equations, can be re-built around the integral-equation solutions we propose as an alternative.

The paper is organized as follows. In Sec.~\ref{sec:eqs} we give, for each species, the equations that are evolved as ODEs and the quantities that are obtained from IEs. In Sec.~\ref{sec:method} we first present the basic idea, then write all the IEs in one general form and explain how they are evaluated efficiently as the system is advanced in time. In Sec.~\ref{sec:approx} we describe the small-scale approximation at late times and the quasi-steady-state approximation for photons at high $k$. In Sec.~\ref{sec:results} we present the accuracy and the cost of the implementation, and we conclude in Sec.~\ref{sec:concl}. Numerical details are collected in the appendices. Throughout the paper we work in the conformal Newtonian gauge, although the code supports both the Newtonian and the synchronous gauge. For the synchronous gauge we refer the reader to Refs.~\cite{Kamionkowski:2021njk,Lee:2025classier} and to App.~\ref{app:sync}.

\section{Perturbation evolution with integral equations}
\label{sec:eqs}
\label{sec:los}

We use the notation of Ma and Bertschinger~\cite{Ma:1995ey} and the conformal Newtonian gauge, $\dd s^2=a^2[-(1+2\psi)\dd\tau^2+(1-2\phi)\dd\vec x^{\,2}]$, where $a$ is the scale factor, $\tau$ the conformal time, $\vec x$ the comoving coordinates, and $\psi$ and $\phi$ the two metric potentials. Overdots are derivatives with respect to $\tau$, and $k$ is the comoving wavenumber. A prime on a Bessel function or kernel is a derivative with respect to its argument.

Photons and massless neutrinos travel with velocity $v=1$ and massive neutrinos of comoving momentum $q$ with $v(\tau)=q/\epsilon(\tau)$ where $\epsilon(\tau)=\sqrt{q^2+a(\tau)^2m^2}$ is the energy. The comoving distance that a particle travels between two times is
\begin{equation}
\chi(\taup,\tau)\equiv\int_{\taup}^{\tau}\!v(\tau'')\,\dd\tau'' .
\label{eq:chi}
\end{equation}
For massless particles $\chi(\taup,\tau)=\tau-\taup$. For massive neutrinos $\chi$ also depends on the momentum $q$, which we do not write explicitly.

For photons, $\kd\equiv an_e\sigma_T$ denotes the opacity, where $n_e$ is the number density of free electrons and $\sigma_T$ the Thomson cross section. The optical depth between two times, and the optical depth from a time $\tau$ to today ($\tau_0$), are
\begin{equation}
\kappa(\taup,\tau)\equiv\int_{\taup}^{\tau}\!\kd(\tau'')\,\dd\tau'',\qquad \kappa(\tau)\equiv\kappa(\tau,\tau_0),
\end{equation}
so that $\kappa(\taup,\tau)=\kappa(\taup)-\kappa(\tau)$.

\begin{table*}[tb]
\caption{Quantities evolved as ODEs and obtained from integral equations, for each species.}
\label{tab:species}
\begin{ruledtabular}
\begin{tabular}{llll}
Species & Evolved as ODEs & From integral equations & Equations\\
\hline
Photons & $\delta_\gamma$, $\theta_\gamma$ & shear $\sg$ and $\Pi=F_{\gamma2}+G_{\gamma0}+G_{\gamma2}$ & \eqref{eq:gode}, \eqref{eq:losphotons} (with $\ell=2$), \eqref{eq:gPi}\\
Massless neutrinos & $\delta_\nu$, $\theta_\nu$ & shear $\snu$ & \eqref{eq:gode} (with $\dot\kappa=0$), \eqref{eq:nusig}\\
Massive neutrinos & none & $\Psi_0$, $\Psi_1$, $\Psi_2$ for each momentum bin $q$ & \eqref{eq:mnuie}\\
\end{tabular}
\end{ruledtabular}
\end{table*}
\begin{figure*}[tb]
\centering
\includegraphics[width=\textwidth]{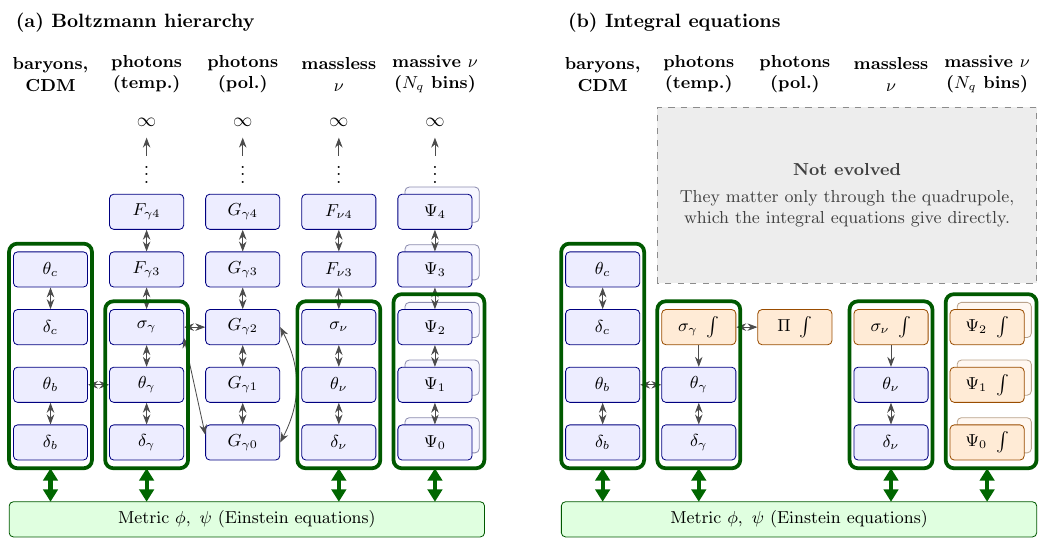}
\caption{Structure of the perturbation equations in Newtonian gauge, (a)~with the Boltzmann hierarchy and (b)~with the integral equations. Each box is a multipole of the photons (temperature and polarization), the massless neutrinos or the massive neutrinos, or the density contrast or velocity divergence of the baryons or CDM. Arrows join quantities that appear in each other's equations. Green outlines enclose the quantities coupled to the metric perturbations through the Einstein equations (thick green arrows): the baryon and CDM variables, and $\ell=0,1,2$ of the photon temperature and of both kinds of neutrinos. In (a), every multipole is evolved, with one tower per momentum bin for massive neutrinos and a second tower for the photon polarization. In (b), the multipoles $\ell\ge3$ and the polarization are not evolved (gray box), since they matter only through the quadrupole, which the integral equations give directly. Blue: evolved as ODEs. Orange ($\int$): obtained from an integral equation. The sources of the integral equations ($\delta_\gamma$, $\theta_b$, the metric and $\Pi$) are not drawn as separate arrows.}
\label{fig:hierarchy}
\end{figure*}

Each species is described by a perturbation of its distribution function, expanded in Legendre multipoles as in Ref.~\cite{Ma:1995ey}: $F_{\gamma\ell}$ for the photon temperature, $G_{\gamma\ell}$ for the photon polarization, $F_{\nu\ell}$ for the massless neutrinos and $\Psi_\ell(q)$ for the massive neutrinos, which depend on the momentum $q$. All of them are functions of $k$ and $\tau$.\footnote{We use the Legendre-polynomial polarization moments $G_{\gamma \ell}$ rather than the total-angular-momentum moments $E_\ell$ and $B_\ell$ \cite{Hu:1997hp,Kamionkowski:2021njk,Kamionkowski:2026ifv} to make clearer contact with \texttt{CLASS}.} The lowest three multipoles of the photons and massless neutrinos are the density contrast, the velocity divergence and the shear, $\delta=F_0$, $\theta=3kF_1/4$ and $\sigma=F_2/2$, respectively.

In the traditional approach, the moments are obtained through solution of a (nominally) infinite set of coupled differential equations.  The metric and the scattering act only on the multipoles $\ell\le2$, and it is only these multipoles that show up as sources in the Einstein equations.  Nevertheless, these multipole moments can only be obtained by simultaneously evolving all the higher moments as well.

Alternatively, however, any given moment can be obtained by integrating the Boltzmann equation along a given line of sight.  This then gives $F_\ell$, $G_\ell$, or $\Psi_\ell$ in terms of the past sources $S_{\ell'}$ with $\ell'\le2$. For all species and moments the result has the same general form,
\begin{align}
F_\ell(\tau)&=e^{-\kappa(\tau_{\rm ini},\tau)}\sum_{\ell'}U_{\ell\ell'}\big[k\chi(\tau_{\rm ini},\tau)\big]\,F_{\ell'}(\tau_{\rm ini})\nonumber\\
&\quad+\int_{\tau_{\rm ini}}^{\tau}\!\dd\taup\,e^{-\kappa(\taup,\tau)}\sum_{\ell'\le2}U_{\ell\ell'}\big[k\chi(\taup,\tau)\big]\,S_{\ell'}(\taup).
\label{eq:los}
\end{align}
Here $U_{\ell\ell'}$ is the free-streaming kernel,
\begin{equation}
U_{\ell\ell'}(x)\equiv(2\ell'+1)\,\frac{\ii^{\,\ell-\ell'}}{2}\int_{-1}^{1}\!\dd\mu\,e^{-\ii\mu x}P_\ell(\mu)P_{\ell'}(\mu),
\label{eq:Udef}
\end{equation}
where $P_\ell$ are the Legendre polynomials. It can be written in terms of the spherical Bessel function $j_\ell(x)$ and its derivatives~\cite{Ji:2022iji}. The first term of Eq.~\eqref{eq:los} is the free streaming of the state at an initial time $\tau_{\rm ini}$, and the second is the contribution of the sources since then. The kernel propagates the multipole $\ell'$ at an earlier time to the multipole $\ell$ at a later time. The source $S_{\ell'}$ of the multipole $\ell'$ contains the metric terms and, for photons, the scattering terms of the Boltzmann equation. The sources differ between the species and are given below. Eq.~\eqref{eq:los} is exact. It is the familiar line-of-sight integral~\cite{Seljak:1996is}, evaluated at time $\tau$ instead of today. Table~\ref{tab:species} lists, for each species, the quantities evolved as ODEs and those obtained from integral equations, and Fig.~\ref{fig:hierarchy} compares this approach with the Boltzmann hierarchy.

\subsection{Photons}
\label{sec:photons}

The photon density contrast $\delta_\gamma$ and velocity divergence $\theta_\gamma$ obey~\cite{Ma:1995ey}
\begin{subequations}
\label{eq:gode}
\begin{align}
\dot\delta_\gamma&=-\tfrac43\theta_\gamma+4\dot\phi,\\
\dot\theta_\gamma&=k^2\left(\frac{\delta_\gamma}{4}-\sg\right)+k^2\psi+\kd(\theta_b-\theta_\gamma),
\label{eqn:photonequations}
\end{align}
\end{subequations}
where $\theta_b$ is the baryon velocity. These two equations are exact and local, and the only higher multipole they contain is the shear $\sg=F_{\gamma2}/2$.

The shear is obtained from the line-of-sight integral Eq.~\eqref{eq:los}, which we write for general $\ell$ as 
\begin{align}
     F_{\gamma\ell}(\tau)&=4\int_{\tau_{\rm ini}}^{\tau}\!\dd\taup\,e^{-\kappa(\taup,\tau)}\Big[\left( \frac{\kd\,\delta_\gamma}{4}+\dot\phi \right) \,j_\ell(x) \nonumber \\ 
     &\quad +\left( \frac{\kd\,\theta_b}{k} + k\psi  \right) \,j_\ell'(x)-\frac{\kd\,\Pi}{8}R_\ell(x)\Big],
\label{eq:losphotons}
\end{align}
with $x=k(\tau-\taup)$ and $R_\ell(x)=-(1/2)\left[ j_\ell(x)+ 3j_\ell''(x)\right]$. This is equivalent to Eq.~(2) in Ref.~\cite{Kamionkowski:2021njk} but written in Newtonian, rather than synchronous, gauge (see Appendix \ref{app:sync} for a discussion). The scattering source contains the combination $\Pi=F_{\gamma2}+G_{\gamma0}+G_{\gamma2}$, which satisfies~\cite{Weinberg:2006ac,Kamionkowski:2021njk,Kamionkowski:2026ifv},
\begin{align}
     \Pi(\tau)&=2\sg(\tau)+9\!\int_{\tau_{\rm ini}}^{\tau}\!\dd\taup\,\kd\,e^{-\kappa(\taup,\tau)}\,\frac{j_2\big[k\chi(\taup,\tau)\big]}{[k\chi(\taup,\tau)]^2}\,\Pi(\taup).
\label{eq:gPi}
\end{align}
The photon IEs, Eqs.~\eqref{eq:losphotons} (with $\ell=2$) and~\eqref{eq:gPi}, replace the photon Boltzmann hierarchies.

Before recombination the photons are tightly coupled to the baryons, and the standard tight-coupling approximation is used for Eqs.~\mbox{\eqref{eq:gode}}~\mbox{\cite{Blas:2011rf,Cyr-Racine:2010qdb}}. We start the IEs at a time $\tau_{\rm ini}$ that lies 40 optical depths before the end of tight coupling. After it, where the IE results are used, the initial-value terms are suppressed by $e^{-\kappa(\tau_{\rm ini},\tau)}<e^{-40}$, which is why Eqs.~\eqref{eq:losphotons} and~\eqref{eq:gPi} contain no initial-value terms.

\subsection{Massless neutrinos}
\label{sec:nu}

The density contrast $\delta_\nu$ and velocity divergence $\theta_\nu$ of the massless neutrinos obey equations of the same form as Eqs.~\eqref{eq:gode} with $\dot\kappa=0$~\cite{Ma:1995ey}.
The shear follows from Eq.~\eqref{eq:los} with $\ell=2$ and $\dot\kappa=0$,
\begin{align}
\snu(\tau)&=\frac12\sum_{\ell'=0}^{3}U_{2\ell'}\big[k\chi(\tau_{\rm ini},\tau)\big]\,F_{\nu\ell'}(\tau_{\rm ini})\nonumber\\
&\quad+2\!\int_{\tau_{\rm ini}}^{\tau}\!\dd\taup\,\Big[\dot\phi\,j_2\big[k\chi(\taup,\tau)\big]+k\psi\,j_2'\big[k\chi(\taup,\tau)\big]\Big],
\label{eq:nusig}
\end{align}
with the initial multipoles $F_{\nu\ell'}(\tau_{\rm ini})$, $\ell'\le3$, from the initial conditions at $\tau_{\rm ini}$, when the mode is far outside the horizon. The multipoles $\ell'\ge4$ of the initial state are of order $(k\tau_{\rm ini})^4$ and are neglected.

\subsection{Massive neutrinos}
\label{sec:mnu}

We take $\Psi_0$, $\Psi_1$ and $\Psi_2$, the multipoles that the rest of the system needs (see below), from Eq.~\eqref{eq:los}, for each momentum bin:
\begin{align}
\Psi_\ell(q,\tau)&=\sum_{\ell'=0}^{3}U_{\ell\ell'}\big[k\chi(\tau_{\rm ini},\tau)\big]\,\Psi_{\ell'}(q,\tau_{\rm ini})\nonumber\\
&\quad-\frac{\dd\ln f_0}{\dd\ln q}\int_{\tau_{\rm ini}}^{\tau}\!\dd\taup\,\Big[\dot\phi\,j_\ell\big[k\chi(\taup,\tau)\big]\nonumber\\
&\hspace{9em}+\frac{\epsilon k}{q}\,\psi\,j_\ell'\big[k\chi(\taup,\tau)\big]\Big],
\label{eq:mnuie}
\end{align}
for $\ell=0,1,2$.

The massive neutrinos enter the Einstein equations only through momentum integrals of these three multipoles~\cite{Ma:1995ey}, weighted by the unperturbed distribution $f_0(q)$:
\begin{subequations}
\label{eq:mnumoments}
\begin{align}
\delta\rho&=4\pi a^{-4}\!\int\!q^2\dd q\,\epsilon\,f_0\,\Psi_0,\\
\delta p&=\frac{4\pi}{3}a^{-4}\!\int\!q^2\dd q\,\frac{q^2}{\epsilon}\,f_0\,\Psi_0,\\
(\bar\rho+\bar p)\,\theta&=4\pi k\,a^{-4}\!\int\!q^2\dd q\,q\,f_0\,\Psi_1,\\
(\bar\rho+\bar p)\,\sigma&=\frac{8\pi}{3}a^{-4}\!\int\!q^2\dd q\,\frac{q^2}{\epsilon}\,f_0\,\Psi_2,
\end{align}
\end{subequations}
where $\bar\rho$ and $\bar p$ are the background energy density and pressure.  In practice these integrals are evaluated by a quadrature over $N_q$ discrete momentum bins.
\section{Efficient evaluation of\\the integral equations}
\label{sec:method}

The integral equations are solved together with the rest of the system, i.e.\ the ODEs of Sec.~\ref{sec:eqs} and the Einstein equations. They are evaluated on a grid of times, which we call nodes (Sec.~\ref{sec:disc}), and the solution advances from one node to the next. At each advance the sources of the integral equations are known at the current node and at all earlier nodes, and we compute the quantities given by the integral equations, $\sg$, $\Pi$, $\snu$ and $\Psi_\ell(q)$, at the new node. We call these quantities the IE variables. They consist of two contributions: one from the sources at earlier times, which are known, and one from the sources at the new node. For massless neutrinos the second contribution vanishes, because the kernels vanish at zero separation, and for photons it involves only $\Pi$ itself and is solved in closed form. For these two species we therefore compute the IE variables at the new node first, which requires neither the ODE variables nor the metric there, and then advance the ODEs and the Einstein equations to it with them. For massive neutrinos the sources at the new node are the metric potentials, which depend in turn on the neutrinos. The second contribution and the Einstein equations are then solved together, by a local iteration that does not recompute the contribution of the earlier sources.\footnote{The idea is the same as in the iterative method of Ref.~\cite{Lee:2025classier} except that there the metric over the whole history is iterated, while here only the metric at the new node is iterated.} The three cases are described in Sec.~\ref{sec:advance} (Fig.~\ref{fig:overview}, Table~\ref{tab:newest}).

Of the two contributions to the IE variables, the one from the earlier sources is the costly one. It is a convolution of the sources with the kernel over the whole past.  As we show below, though, this nominally $O(N^2)$ calculation can be reduced to an $O(N)$ calculation by writing the kernel as a sum of separable kernels. With the kernel approximately separable for times far in the past, their contribution is carried by a fixed number of running sums, which are updated at each node, and only the recent past is integrated directly.

\subsection{Preliminary: Convolutions with\\separable kernels}

We begin by showing with a simple example how a convolution with a separable kernel is evaluated. Suppose we have a function $Y(\tau)$ obtained as a convolution,
\begin{equation}
     Y(\tau) = \int_0^\tau\, d\tau'\, S(\tau') \mathcal K(\tau-\tau'),
\label{eqn:convolution}     
\end{equation}
of some source $S(\tau')$ with a kernel $\mathcal K(\tau-\tau')$.  If we want to evaluate this at $N$ different values of $x$ from $\tau=0$ to some $\tau_{\rm max}$ then we require $O(N^2)$ evaluations of the source, since the integral at each value of $N$ requires $O(N)$ function evaluations.  If, however, the kernel $\mathcal K(\tau-\tau')$ is separable---i.e., if it can be written $K(\tau-\tau')=f_1(\tau)f_2(\tau')$---then the problem simplifies tremendously.  Suppose that in this case, the function has been obtained at some value of $\tau$:
\begin{equation}
     Y(\tau)= f_1(\tau)\int_0^\tau\, d\tau' S(\tau') f_2(\tau').
\end{equation}
The value at some slightly larger value can then be written
\begin{eqnarray}
     Y(\tau+\Delta \tau) &=& f_1(\tau+\Delta \tau) \int_0^{\tau+\Delta \tau}\, d\tau'\, S(\tau') f_2(\tau') \nonumber \\
     & =& f_1(\tau+\Delta \tau) \left[    \int_0^{\tau}\, d\tau'\, S(\tau') f_2(\tau') \right. \nonumber \\
     & &\qquad +\left.  \int_\tau^{\tau+\Delta \tau}\, d\tau'\, S(\tau') f_2(\tau') \right] \nonumber \\
     &=& \frac{f_1(\tau+\Delta \tau)}{f_1(\tau)} Y(\tau) \nonumber \\ & & \qquad +  f_1(\tau+\Delta \tau)  \int_\tau^{\tau+\Delta \tau}\, d\tau'\, S(\tau') f_2(\tau').\nonumber\\
\label{eqn:simpleidea}     
\end{eqnarray}
I.e., the value at $Y(\tau+\Delta \tau)$ can be obtained by multiply $Y(\tau)$ by some number and then adding the integral over the small range $\tau \to \tau+\Delta \tau$.  Evaluating $Y(\tau)$ over the entire range of $\tau$ thus requires $O(N)$ computational effort.  Although the cosmological kernels are not separable, they can be well approximated as the sum of separable kernels.

\subsection{General form}
\label{sec:general}

Equations~\eqref{eq:losphotons}, \eqref{eq:gPi}, \eqref{eq:nusig} and~\eqref{eq:mnuie} are all convolutions of this form written in terms of
\begin{equation}
     \xi(\tau)\equiv k\,\chi(\tau_{\rm ini},\tau).
\label{eq:xi}
\end{equation}
Let $Y(\tau)$ stand for any of the IE variables: $\sg$, $\Pi$, $\snu$, or $\Psi_\ell(q)$ (for $\Pi$, its integral part $\Pi-2\sg$). Then
\begin{equation}
\begin{aligned}Y(\tau)&=Y_{\rm ini}(\tau)+\sum_r\int_{\tau_{\rm ini}}^{\tau}\!\dd\taup\,\lambda_r(\taup)\,e^{-\kappa(\taup,\tau)}\\&\qquad\qquad\times\K_r\big(\xi(\tau)-\xi(\taup)\big)\,S_r(\taup),\end{aligned}
\label{eq:general}
\end{equation}
 where $Y_{\rm ini}$ is the first term of Eq.~\eqref{eq:los}. Each pair of an $\ell'$ and a source in the sum over $\ell'\le2$ of Eq.~\eqref{eq:los} is one term $r$: $\K_r$ is the corresponding $U_{\ell\ell'}$, up to a numerical factor, and $S_r$ is the source, with the factor $\kd$ of the scattering sources taken out as $\lambda_r$. Table~\ref{tab:general} lists these ingredients for each IE.

\begin{table}[tb]
\caption{The integral equations of Sec.~\ref{sec:eqs} as instances of Eq.~\eqref{eq:general}, one row per source term $r$. Arguments are omitted.}
\label{tab:general}
\begin{ruledtabular}
\begin{tabular}{lccc}
Variable $Y$ & $\lambda_r\,e^{-\kappa}$ & $\K_r(x)$ & $S_r$\\
\hline
$\sg$ & $\kd\,e^{-\kappa}$ & $j_2$ & $\delta_\gamma/2$\\
 & $\kd\,e^{-\kappa}$ & $j_2'$ & $2\theta_b/k$\\
 & $\kd\,e^{-\kappa}$ & $j_2+3j_2''$ & $\Pi/8$\\
 & $e^{-\kappa}$ & $j_2$ & $2\dot\phi$\\
 & $e^{-\kappa}$ & $j_2'$ & $2k\psi$\\
$\Pi-2\sg$ & $\kd\,e^{-\kappa}$ & $9j_2/x^2$ & $\Pi$\\
\hline
$\snu$ & 1 & $j_2$ & $2\dot\phi$\\
 & 1 & $j_2'$ & $2k\psi$\\
\hline
$\Psi_\ell(q)$ & 1 & $j_\ell$ & $-\dfrac{\dd\ln f_0}{\dd\ln q}\,\dot\phi$\rule{0pt}{3.2ex}\\[1.2ex]
 & 1 & $j_\ell'$ & $-\dfrac{\dd\ln f_0}{\dd\ln q}\,\dfrac{\epsilon k}{q}\,\psi$\\[1.2ex]
\end{tabular}
\end{ruledtabular}
\end{table}

\subsection{Separating the kernel}
\label{sec:sep}

 Since $\kappa(\taup,\tau)=\kappa(\taup)-\kappa(\tau)$, each term of the integrand in Eq.~\eqref{eq:general} is a product of three factors,
\begin{equation}
\underbrace{e^{\kappa(\tau)}}_{\text{current time}}\times\underbrace{\lambda_r(\taup)\,e^{-\kappa(\taup)}\,S_r(\taup)}_{\text{earlier time}}\times\underbrace{\K_r\big(\xi(\tau)-\xi(\taup)\big)}_{\text{both}} .
\label{eq:three}
\end{equation}
With $x\equiv\xi(\tau)-\xi(\taup)$, we show below that for large argument, $x\ge x_0$, a kernel can be well approximated by a sum of products of a function of $\tau$ and a function of $\taup$. This divides the integral into two parts. In the part with $x\ge x_0$, which we call the \emph{distant past}, each term of the sum gives an ordinary integral, whose integrand depends on $\taup$ alone. It is accumulated as the solution advances, instead of being evaluated again. In the part with $x<x_0$, the \emph{recent past}, this approximation does not hold, and the integral is evaluated without separating the kernels.

\paragraph*{Structure of the kernels.} Every kernel in Table~\ref{tab:general} is a combination of spherical Bessel functions and their derivatives. Each of these is, exactly, an oscillation times a few inverse powers of the argument:
\begin{equation}
\K_r(x)={\rm Re}\Big[e^{\ii x}\sum_{m=1}^{5}q^{(r)}_m\,x^{-m}\Big],
\label{eq:kform}
\end{equation}
with complex constants $q^{(r)}_m$ (Table~\ref{tab:qm}). The individual terms of Eq.~\eqref{eq:kform} diverge at small $x$ and cancel almost completely. At large argument there is no such cancellation, and each inverse power $x^{-m}$ can be written as an integral 
\begin{equation}
x^{-m}=\frac{1}{\Gamma(m)}\int_{-\infty}^{\infty}\!\dd s\;e^{ms}\,e^{-xe^{s}},
\label{eq:laplace}
\end{equation}
over decaying exponentials $e^{-ax}$, with decay rates $a=e^{s}$~\cite{Beylkin:2005,Beylkin:2010,Braess:2005}. Here $\Gamma(m)$ is the gamma function.

\begin{table}[tb]
\caption{Constants $q^{(r)}_m$ of Eq.~\eqref{eq:kform} for the kernels of Table~\ref{tab:general}. Blank entries are zero.}
\label{tab:qm}
\begin{ruledtabular}
\begin{tabular}{lccccc}
$\K_r(x)$ & $m=1$ & $m=2$ & $m=3$ & $m=4$ & $m=5$\\
\hline
$j_0$ & $-\ii$ & & & & \\
$j_0'$ & $1$ & $\ii$ & & & \\
$j_1$ & $-1$ & $-\ii$ & & & \\
$j_1'$ & $-\ii$ & $2$ & $2\ii$ & & \\
$j_2$ & $\ii$ & $-3$ & $-3\ii$ & & \\
$j_2'$ & $-1$ & $-4\ii$ & $9$ & $9\ii$ & \\
$j_2+3j_2''$ & $-2\ii$ & $12$ & $48\ii$ & $-108$ & $-108\ii$\\
$9j_2/x^2$ & & & $9\ii$ & $-27$ & $-27\ii$\\
\end{tabular}
\end{ruledtabular}
\end{table}

We evaluate the integral with the trapezoidal rule, with step $\Delta s$, which gives a sum over $P$ decay rates $a_p$, spaced evenly in $s$:
\begin{equation}
x^{-m}\simeq\sum_{p=1}^{P}w_{m,p}\,e^{-a_px},\qquad w_{m,p}=\frac{\Delta s\,a_p^{\,m}}{\Gamma(m)}.
\label{eq:soe}
\end{equation}
Together with the oscillating factor $e^{\ii x}$ of Eq.~\eqref{eq:kform}, each term of Eq.~\eqref{eq:soe} forms the exponential of a difference, which is separable:
\begin{equation}
e^{(\ii-a_p)x}=e^{(\ii-a_p)\xi(\tau)}\;e^{-(\ii-a_p)\xi(\taup)} .
\label{eq:expfac}
\end{equation}
For $x\ge x_0$ the kernel then becomes~\cite{Alpert:2000,Lubich:2002,Jiang:2017}
\begin{equation}
\begin{aligned}&\K_r\big(\xi(\tau)-\xi(\taup)\big)\\&\quad\simeq{\rm Re}\sum_{p=1}^{P}c^{(r)}_p\;e^{(\ii-a_p)\xi(\tau)}\;e^{-(\ii-a_p)\xi(\taup)},\end{aligned}
\label{eq:separated}
\end{equation}
with $c^{(r)}_p=\sum_mq^{(r)}_m\,w_{m,p}$. The number $P$ of terms grows only logarithmically with the range of $x$, and hence with $k$. It is several tens, and it increases by about five for each decade in $k$ (Table~\ref{tab:soe}). The relative error of each power $x^{-m}$ is at most $\mathcal{O}(10^{-5})$ at the default $\Delta s=0.5$, and falls exponentially as $\Delta s$ is reduced (App.~\ref{app:soe}). For the boundary between the distant and the recent past we use $x_0=3$, where the terms of Eq.~\eqref{eq:kform} do not yet cancel strongly, so that the separated kernels inherit the small error of Eq.~\eqref{eq:soe}.

\paragraph*{The distant past.} The distant past exists when $\xi(\tau)>x_0$, and extends from $\tau_{\rm ini}$ to the time $\tau_\times(\tau)$ at which $\xi(\tau)-\xi(\tau_\times)=x_0$ [Fig.~\ref{fig:overview}(a)]. Its contribution follows from inserting the separated kernel into Eq.~\eqref{eq:general}:
\begin{equation}
Y_{\rm far}(\tau)={\rm Re}\sum_{p=1}^{P}\A_p(\tau),
\end{equation}
where
\begin{equation}
\A_p(\tau)\equiv\alpha_p(\tau)\int_{\tau_{\rm ini}}^{\tau_\times(\tau)}\!\!\dd\taup\,\beta_p(\taup)\sum_rc^{(r)}_p\,\lambda_r(\taup)\,S_r(\taup),
\label{eq:accdef}
\end{equation}
with
\begin{align}
\alpha_p(\tau)&\equiv\exp\!\big[\kappa(\tau)+(\ii-a_p)\,\xi(\tau)\big],\\
\beta_p(\taup)&\equiv\exp\!\big[-\kappa(\taup)-(\ii-a_p)\,\xi(\taup)\big].
\end{align}
The convolution over the distant past has thus been reduced to $P$ ordinary integrals, the accumulators $\A_p$. When the current time advances from $\tau$ to $\tau+\Delta\tau$, each accumulator is multiplied by $\alpha_p(\tau+\Delta\tau)/\alpha_p(\tau)$, and the interval that has just entered the distant past is added, as in Eq.~\eqref{eqn:simpleidea}.

\paragraph*{Result.} Together with the recent past, $\taup>\tau_\times$, where the kernels are not separated, the integral equation~\eqref{eq:general} becomes
\begin{equation}
\begin{aligned}
Y(\tau)&\simeq Y_{\rm ini}(\tau)+{\rm Re}\sum_{p=1}^{P}\A_p(\tau)\\
&\quad+\sum_r\int_{\tau_\times(\tau)}^{\tau}\!\!\dd\taup\,\lambda_r(\taup)\,e^{-\kappa(\taup,\tau)}\\
&\qquad\qquad\times\K_r\big(\xi(\tau)-\xi(\taup)\big)\,S_r(\taup).
\end{aligned}
\label{eq:nearfar}
\end{equation}
Since the recent past needs a fixed number of kernel evaluations per step, and the accumulators need $P$ complex multiplications per step, the total cost is linear in the number of steps $N$.

\subsection{Discretization}
\label{sec:disc}

We evaluate the integrals in the accumulators and over the recent past, Eqs.~\eqref{eq:accdef} and~\eqref{eq:nearfar}, on a grid of $N$ nodes $\tau_i$. The nodes are fixed for each wavenumber and species, independently of the steps of the ODE integrator. For photons, the node spacing resolves three time scales of the integrand: the oscillation of the kernel, of period $2\pi$ in $\xi$, the variation of the sources, and the variation of the visibility function. For massless neutrinos it resolves the first two, and for massive neutrinos, treated differently, only the variation of the sources. From here on, we call the node at which $Y$ is being evaluated the output node, $\tau_f$.

\subsubsection{Photons and massless neutrinos}
\label{sec:discphot}
We evaluate the integrals between nodes by replacing the product   $\K_rS_r$ by a cubic polynomial through four neighboring nodes and then integrating the polynomial with the visibility function $\lambda_r(\taup)e^{-\kappa(\taup,\tau_f)}$, which is unity for massless neutrinos (Table~\ref{tab:general}). Eq.~\eqref{eq:general} is thus approximated,
\begin{equation}
Y(\tau_f)\simeq Y_{\rm ini}(\tau_f)+\sum_r\sum_{i\le f}C^{(r)}_{fi}\,\K_r\big(\xi(\tau_f)-\xi(\tau_i)\big)\,S_r(\tau_i),
\label{eq:discrete}
\end{equation}
with quadrature weight $C^{(r)}_{fi}$ (Appendix~\ref{app:quad})
that are written,
\begin{equation}
C^{(r)}_{fi}=e^{-\kappa(\tau_i,\tau_f)}\,D^{(r)}_i=e^{\kappa(\tau_f)}\times e^{-\kappa(\tau_i)}\,D^{(r)}_i.
\label{eq:Csep}
\end{equation}
Here $D^{(r)}_i$ does not depend on the output node and is therefore computed once per wavenumber, before the evolution (App.~\ref{app:quad}). Eq.~\eqref{eq:Csep} holds for every node except the few most recent ones, whose weights still change as the solution advances. For massless neutrinos $C^{(r)}_{fi}=D^{(r)}_i$.

The recent past in Eq.~\eqref{eq:nearfar} corresponds to the part of the sum of Eq.~\eqref{eq:discrete} over the nodes with $\xi(\tau_f)-\xi(\tau_i)<x_0$, denoted $i\in{\rm near}$ below. For the other nodes, $i\in{\rm far}$, which form the distant past, the separated kernel and Eq.~\eqref{eq:Csep} turn the accumulators of Eq.~\eqref{eq:accdef} into sums over nodes,
\begin{equation}
\A_p(\tau_f)=\alpha_p(\tau_f)\sum_{i\,\in\,{\rm far}}\beta_p(\tau_i)\sum_rc^{(r)}_p\,D^{(r)}_i\,S_r(\tau_i),
\label{eq:accnodes}
\end{equation}
and the update from $\tau_{f-1}$ to $\tau_f$ adds the terms of the nodes that have just entered the distant past. The discretized equation is then
\begin{align}
Y(\tau_f)&\simeq Y_{\rm ini}(\tau_f)+{\rm Re}\sum_{p=1}^{P}\A_p(\tau_f)\nonumber\\
&\quad+\sum_r\sum_{i\,\in\,{\rm near}}C^{(r)}_{fi}\,\K_r\big(\xi(\tau_f)-\xi(\tau_i)\big)\,S_r(\tau_i).
\label{eq:nearfardisc}
\end{align}

\begin{figure*}[tb]
\centering
\includegraphics[width=\textwidth]{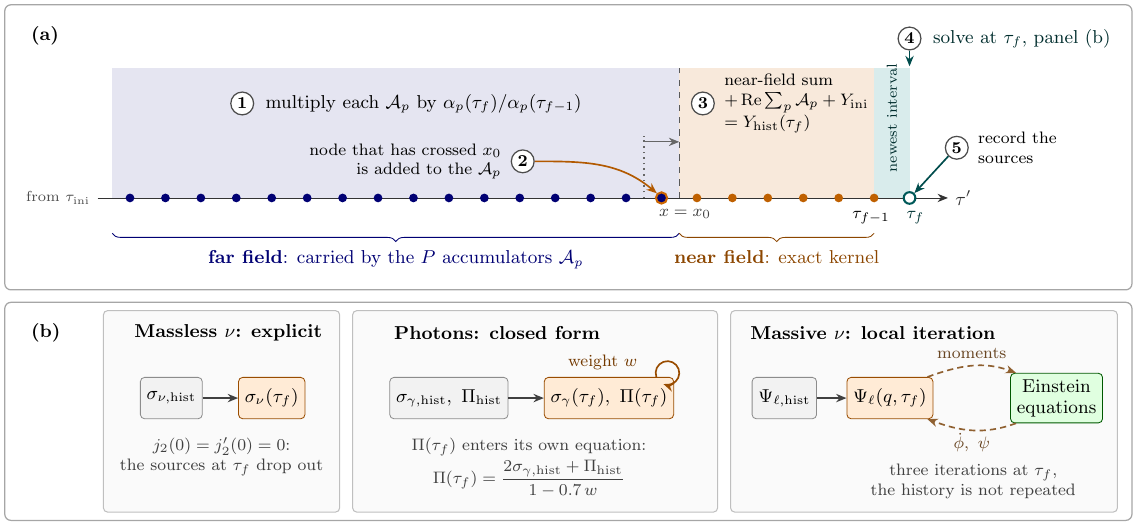}
\caption{One advance, from $\tau_{f-1}$ to the new node $\tau_f$. (a)~The nodes of an integral equation as a function of the earlier time $\taup$, with $x\equiv\xi(\tau_f)-\xi(\taup)$. The circled numbers give the order of the operations. The accumulators, which hold the distant past, are multiplied by one factor (1) and receive the node that has just left the recent past (2). The recent past is summed without separating the kernel. (3) Together with the initial term, this gives the history $Y_{\rm hist}(\tau_f)$, which involves only known sources. The IE variables at the new node are then solved for (4), and the sources there are recorded (5).  (b)~How the new node is solved for each species (Table~\ref{tab:newest}). For massless neutrinos the sources at $\tau_f$ do not enter. For photons $\Pi(\tau_f)$ enters its own equation, through the weight $w$ of the newest node, and is solved in closed form, Eq.~\eqref{eq:newest}. For massive neutrinos the moments and the metric sources at $\tau_f$ are found together by a local iteration with the Einstein equations (dashed arrows), without recomputing the history.}
\label{fig:overview}
\end{figure*}

\subsubsection{Massive neutrinos}
\label{sec:discmnu}
In the scheme above the grid has to resolve the oscillation of the kernel. For massive neutrinos this would have to be done for every momentum bin. We therefore interpolate only the sources and integrate the kernel against them analytically, on a single grid for all momentum bins.  Here, we take $\chi(\tau)\equiv\chi(\tau_{\rm ini},\tau)=\xi(\tau)/k$ as the integration variable. With $\dd\chi=(q/\epsilon)\,\dd\tau$, the second term of Eq.~\eqref{eq:mnuie} becomes
\begin{equation}
\frac{\dd\ln f_0}{\dd\ln q}\sum_{g=0,1}\int_0^{\chi(\tau)}\!\dd\chi'\,\K^g_\ell\big(k[\chi(\tau)-\chi']\big)\,G_g(\chi'),
\label{eq:mnuchi}
\end{equation}
with the kernels $\K^0_\ell=j_\ell$ and $\K^1_\ell=j_\ell'$ and $G_g=(\epsilon/q)\,S_g/(\dd\ln f_0/\dd\ln q)$, where $S_g$ are the sources of Table~\ref{tab:general}. On the interval $j$, the source is replaced by the cubic through its values at the nodes $j-2,\dots,j+1$ (App.~\ref{app:quad}),
\begin{equation}
G_g(\chi')\simeq\sum_{b=j-2}^{j+1}L_{j,b}(\chi')\,G_g(\chi_b),
\end{equation}
where $\chi_b\equiv\chi(\tau_b)$ and $L_{j,b}$ is the cubic that equals one at node $b$ and zero at the other three nodes.  The discretized equation is then a weighted sum of the sources at the nodes,
\begin{align}
\Psi_\ell(q,\tau)&\simeq\Psi_{\ell,\rm ini}(q,\tau)+\frac{\dd\ln f_0}{\dd\ln q}\sum_{g=0,1}\Big[{\rm Re}\sum_{p=1}^{P}c^{\ell g}_p\,\A^{g}_p(\tau)\nonumber\\
&\qquad+\sum_{j\,\in\,{\rm near}}\;\sum_{b=j-2}^{j+1}W^{\ell g}_{j,b}(\tau)\,G_g(\chi_b)\Big],
\label{eq:nearfarmnu}
\end{align}
where the accumulators are
\begin{align}
\A^{g}_p(\tau)&=\alpha_p(\tau)\sum_{j\,\in\,{\rm far}}\;\sum_{b=j-2}^{j+1}E^{(p)}_{j,b}\,G_g(\chi_b),
\label{eq:accmnu}
\end{align}
with $\Psi_{\ell,\rm ini}$ the first term of Eq.~\eqref{eq:mnuie}, $c^{\ell g}_p$ the constants of Eq.~\eqref{eq:separated} for the kernel $\K^g_\ell$, and with the weights
\begin{align}
W^{\ell g}_{j,b}(\tau)&=\int_{\chi_j}^{\chi_{j+1}}\!\!\dd\chi'\,\K^g_\ell\big(k[\chi(\tau)-\chi']\big)\,L_{j,b}(\chi'),\nonumber\\
E^{(p)}_{j,b}&=\int_{\chi_j}^{\chi_{j+1}}\!\!\dd\chi'\,\beta_p(\chi')\,L_{j,b}(\chi').
\label{eq:mnuweights}
\end{align}
The factors $\alpha_p$ and $\beta_p$ are those of Sec.~\ref{sec:sep}, with $\kappa=0$.  We evaluate the weights $W^{\ell g}_{j,b}$ with a Taylor expansion of the kernel. This reduces the sum over the recent past to integrals of the source weighted by powers of the distance from the last node, which do not depend on $\tau$ (App.~\ref{app:quad}). The recent past also includes the newest interval, which runs from the last node to $\chi(\tau)$ and requires special care, as we now discuss.

\subsection{Advancing the solution in time}
\label{sec:advance}

The discretized equations of Sec.~\ref{sec:disc} include a contribution to $Y(\tau_f)$ from sources evaluated at $\tau_f$ and must therefore be evaluated, together with the ODEs, implicitly. For photons and massless neutrinos, we separate the term $i=f$ of the newest node in Eq.~\eqref{eq:discrete} from  the earlier ones:
\begin{equation}
Y(\tau_f)=Y_{\rm hist}(\tau_f)+\sum_rC^{(r)}_{ff}\,\K_r(0)\,S_r(\tau_f).
\label{eq:newsplit}
\end{equation}
Here the history $Y_{\rm hist}(\tau_f)$ is $Y_{\rm ini}(\tau_f)$ plus the contributions of the earlier nodes, $i<f$, which involve only known sources, and $C^{(r)}_{ff}$ is the coefficient of the newest node. Whether the last term matters is decided by the value of the kernel at zero separation, $\K_r(0)$. The three cases that occur are summarized in Table~\ref{tab:newest} and treated in turn.

\begin{table}[tb]
\caption{The unknown at the new node and how it is determined.}
\label{tab:newest}
\begin{ruledtabular}
\begin{tabular}{lll}
Species & Unknown at the new node & Closure\\
\hline
Massless $\nu$ & none & explicit\\
Photons & $\Pi(\tau_f)$ & closed form, Eq.~\eqref{eq:newest}\\
Massive $\nu$ & metric at the new time & local iteration\\
\end{tabular}
\end{ruledtabular}
\end{table}

\paragraph*{Massless neutrinos.} 
Both kernels vanish at zero separation, $j_2(0)=j_2'(0)=0$, the sources at $\tau_f$ drop out, and
$\snu(\tau_f)=\sigma_{\nu,\rm hist}(\tau_f)$.

\paragraph*{Photons.} For the same reason $\delta_\gamma$, $\theta_b$, $\dot\phi$ and $\psi$ at $\tau_f$ drop out of Eq.~\eqref{eq:losphotons}. Only $\Pi(\tau_f)$ remains, through the values of the kernels at zero separation, which turns Eqs.~\eqref{eq:losphotons} and~\eqref{eq:gPi} into two linear algebraic equations for $\sg(\tau_f)$ and $\Pi(\tau_f)$ (App.~\ref{app:newest}). Their solution is, with $w\equiv C^{(r)}_{ff}$ for the scattering sources [Eq.~\eqref{eq:Cff}] \cite{Kamionkowski:2021njk},
\begin{equation}
\boxed{\begin{aligned}\Pi(\tau_f)&=\frac{2\sigma_{\gamma,\rm hist}(\tau_f)+\Pi_{\rm hist}(\tau_f)}{1-\frac{7}{10}\,w},\\[2pt] \sg(\tau_f)&=\sigma_{\gamma,\rm hist}(\tau_f)+\frac{w}{20}\,\Pi(\tau_f).\end{aligned}}
\label{eq:newest}
\end{equation}
Together with the integration of the IEs alongside the ODEs, this step allows the photon IEs to be solved without iteration. Further remarks are provided in App.~\ref{app:newest}.

\paragraph*{Massive neutrinos.} For massive neutrinos only the source is interpolated (Sec.~\ref{sec:discmnu}), and the contribution of the newest interval contains the metric sources at the new time. Unlike for photons, the unknown is not another IE variable but the metric, which the Einstein equations determine from all species, including these neutrino moments. Hence the metric and the neutrino moments at the new time are found together by a few local iterations, without recomputing the history [Fig.~\ref{fig:overview}(b)]. The only unknowns of the iteration are the two metric sources $\dot\phi$ and $\psi$ at the new time.   We find that three iterations suffice, at negligible cost (App.~\ref{app:newest}).

How the advance is coupled to the implicit integrator \texttt{ndf15} of \texttt{CLASS} is described in App.~\ref{app:evolver}.

\section{Approximations}
\label{sec:approx}
In two regimes the IEs can be replaced by approximations that are much cheaper to evaluate. At late times they are replaced by the small-scale approximation (Sec.~\ref{sec:ssa}). For photons at high $k$, the IE is replaced earlier, once Silk damping has erased the acoustic oscillation, by a quasi-steady-state approximation (Sec.~\ref{sec:qsa}).

\subsection{Small-scale approximation at late times}
\label{sec:ssa}

In \texttt{CLASS}, the photon and massless neutrino hierarchies are replaced after decoupling by a radiation-streaming approximation (RSA)~\cite{Blas:2011rf}. In \texttt{CLASSIER}, the massive neutrino IEs are replaced at late times by a small-scale approximation (SSA)~\cite{Lee:2025ssa}, which resembles the RSA but preserves the small-amplitude oscillations from free streaming.

Here we implement the SSA for all three species. It starts at a switch time $\tau_*$, which depends on the wavenumber and the species and, for massive neutrinos, on the momentum bin (see below). The SSA speeds up the computation at late times, because the IEs no longer need to be advanced in time.

We re-derive the SSA in a slightly different way from Ref.~\cite{Lee:2025ssa} to show how the SSA solution is matched to the IE at earlier times.  At a time $\tau>\tau_*$, we split the integral over $\taup$ in Eq.~\eqref{eq:general} at $\taup=\tau_*$:
\begin{align}
    Y(\tau)&={Y_{\rm early}}(\tau)+{Y_{\rm late}}(\tau),\\
    {Y_{\rm early}}(\tau)&\equiv Y_{\rm ini}(\tau)+\sum_r\int_{\tau_{\rm ini}}^{\tau_*}\!\dd\taup\,\mathcal I_r(\tau,\taup),\nonumber\\
    {Y_{\rm late}}(\tau)& \equiv\sum_r\int_{\tau_*}^{\tau} \!\dd\taup\,\mathcal I_r(\tau,\taup),\nonumber
\end{align}
where $\mathcal I_r(\tau,\taup)\equiv\lambda_r(\taup)\,e^{-\kappa(\taup,\tau)}\,\K_r\big[\xi(\tau)-\xi(\taup)\big]\,S_r(\taup)$ is the integrand of Eq.~\eqref{eq:general}. The first part, $Y_{\rm early}$,  is the contribution of the sources before $\tau_*$, propagated to the current time $\tau$. The second part, $Y_{\rm late}$, is the contribution of the sources after $\tau_*$.

The term $Y_{\rm early}$ provides an exact description of the free streaming to time $\tau$ of the complete state at $\tau_*$. It is given by Eq.~\eqref{eq:nearfardisc} for photons and massless neutrinos and by Eq.~\eqref{eq:nearfarmnu} for massive neutrinos, evaluated at $\tau$ with the sums running up to $\tau_*$.

We then approximate the remainder $Y_{\rm late}$ at leading order by repeated integration by parts. This expresses $Y_{\rm late}$ through the sources and their derivatives at the two end points, each step gaining a factor of order $aH/k$, or $\kd/k$ for photons. At first order, for a metric source $S$ and a species that moves at the speed of light,
\begin{align}
     &\int_{\tau_*}^{\tau}\!\!\dd\taup\,j_\ell\big(\xi(\tau)-\xi(\taup)\big)\,S(\taup)\nonumber\\
    &\qquad\simeq\frac1k\Big[{\mathcal J}_\ell\big(\xi(\tau)-\xi(\tau_*)\big)\,S(\tau_*)-{\mathcal J}_\ell(0)\,S(\tau)\Big],\\
    &\int_{\tau_*}^{\tau}\!\!\dd\taup\,j_\ell'\big(\xi(\tau)-\xi(\taup)\big)\,S(\taup)\nonumber\\
    &\qquad\simeq\frac1k\Big[j_\ell\big(\xi(\tau)-\xi(\tau_*)\big)\,S(\tau_*)-j_\ell(0)\,S(\tau)\Big],
\end{align}
with ${\mathcal J}_\ell(x)\equiv-\int_x^\infty j_\ell(y)\,\dd y$.  For a massive neutrino momentum bin the same expressions hold with the distance $\chi'$ in place of $\taup$ and $S\,\epsilon/q$ in place of $S$.

The size of the neglected terms follows from the form of the integration by parts. Since $\dd {\mathcal J}_\ell(x)/\dd x=j_\ell(x)$, the term neglected in the first expression is
\begin{equation}
\frac1k\int_{\tau_*}^{\tau}\!\!\dd\taup\,{\mathcal J}_\ell\big(\xi(\tau)-\xi(\taup)\big)\,\dot S(\taup),
\end{equation}
and in the second it is the same with $j_\ell$ in place of ${\mathcal J}_\ell$. This is an integral of the same form as $Y_{\rm late}$, with a kernel that also decays as $1/x$ and with the source $S$ replaced by $\dot S/k$. It is therefore the response, slowly varying part and oscillations alike, to a source smaller than $S$ by a factor of order $aH/k$. For a massive neutrino momentum bin the factor is $aH\epsilon/(kq)$, the expansion parameter of Ref.~\cite{Lee:2025ssa}, and for photons the derivative also acts on the visibility function, which gives $\kd/k$. Each further step gains another such factor. The approximation is thus valid for sources that vary on the Hubble time rather than on the period $2\pi/k$.

These expressions are equivalent to those of Ref.~\cite{Lee:2025ssa}. Unlike there, the free streaming of the state at $\tau_*$ comes from the stored sources, so no multipole of the state at $\tau_*$ is needed, and the SSA here is continuous at $\tau_*$ without a separate matching condition.

With the SSA applied after $\tau_*$, $\delta$ and $\theta$ of photons and massless neutrinos are no longer evolved as ODEs but are also given by $Y_{\rm early}+Y_{\rm late}$, with $\ell=0,1$. Photons switch when $k\tau\ge45$ and $\kd\tau\le0.2$, the same as the radiation-streaming approximation in \texttt{CLASS}, and massless neutrinos when $k\tau\ge60$.  Each massive neutrino momentum bin switches when $k\tau\ge200$ and $aH\epsilon/(kq)\le0.01$. The complete expressions are given in App.~\ref{app:ssa}. 

\begin{figure}[tb]
\centering
\includegraphics[width=\columnwidth,trim= 00 10 00 0]{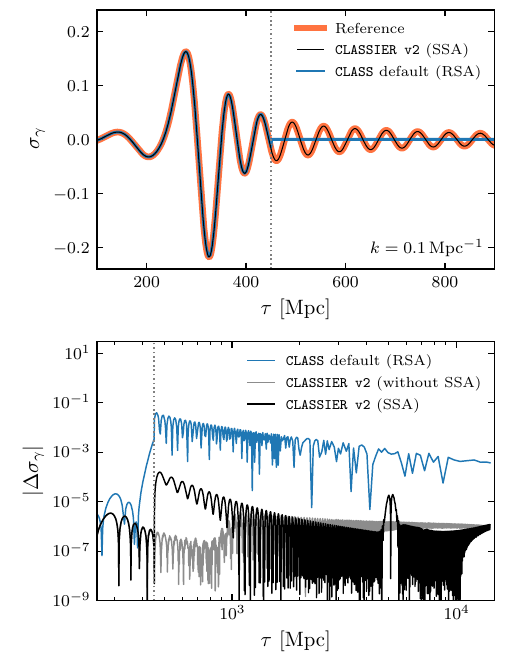}
\caption{Photon shear at $k=0.1\,{\rm Mpc}^{-1}$. Top: $\sg$ from \texttt{CLASSIER v2}, which switches to the SSA at $\tau_*\approx450\,$Mpc (dotted line), from \texttt{CLASS} with its default settings, which switches on the radiation-streaming approximation at the same time (blue), and from the reference (orange), a hierarchy without late-time approximations whose $\ell_{\max}$ is large enough that its truncation does not affect the plotted interval. Bottom: absolute difference from the reference for the same two runs and for \texttt{CLASSIER v2} without the SSA, in which the IE is advanced to the present time (gray).}
\label{fig:ssa}
\end{figure}

Figure~\ref{fig:ssa} shows the photon shear at $k=0.1\,{\rm Mpc}^{-1}$, for which the switch is at $\tau_*\approx450\,$Mpc. The radiation-streaming approximation, which \texttt{CLASS} switches on at the same time, sets the shear to zero, so its error is the shear itself. The SSA follows the oscillation, which is the free streaming of the photons. Its error is largest just after the switch, where it is more than two orders of magnitude smaller than that of the radiation-streaming approximation, and it decays with time. With the SSA this mode takes $28\,$ms on one thread, compared with $132\,$ms when the IE is advanced to the present time.

\subsection{Quasi-steady-state approximation for photons at high \texorpdfstring{$k$}{k}}
\label{sec:qsa}

At $k\gtrsim10\,{\rm Mpc}^{-1}$ most of the time for a mode is spent evolving the photon perturbations between the end of tight coupling and the photon SSA after decoupling, and this time grows roughly as $k$. After Silk damping the acoustic oscillation has a negligible amplitude, but the integrator still resolves it, with steps shorter than its period $2\pi\sqrt3/k$. Here we briefly describe a quasi-steady-state approximation (QSA) for this regime. A more detailed discussion will be presented elsewhere \cite{Lee2026inprep}.

The equations, Eqs.~\eqref{eq:gode}, for the photon monopole and dipole can be combined into a single  equation which is that (see, e.g., Ref.~\cite{Hu:1995en}) for a damped driven simple harmonic oscillator of frequency $\simeq k/\sqrt{3}$. The rapid oscillations that require significant computational resources come from the homogeneous solution, but this is damped as $e^{-(k/k_D)^2}$ \cite{Silk:1967kq,Kaiser:1983nrc}, where $k_D$ is the damping scale.  At late times, the particular solution dominates. It is driven by the metric, which varies slowly, on the Hubble time.

We thus switch the numerical evolution of the photon-perturbation equations to the QSA at a conformal time $\tau_q$ at which $e^{-(k/k_D)^2}\le\epsilon$, with $\epsilon=10^{-6}$. The QSA is used only for $k>1\,{\rm Mpc}^{-1}$, as smaller $k$ are not damped enough before recombination completes. The QSA is implemented by dropping the $\dot\delta_\gamma$, $\dot\theta_\gamma$, and $\sigma_\gamma$ terms in Eqs.~(\ref{eq:gode}).\footnote{For $\kd\gg k$, the solution approaches  $\delta_\gamma/4=-(1+R)\psi$, where $R=3\rho_b/(4\rho_\gamma)$ is the baryon-to-photon momentum-density ratio, the driven solution of the damped photon--baryon oscillator. For $\kd\ll k$ it reduces to $\delta_\gamma=-4\psi$ and $\theta_\gamma=3\dot\phi$.}
\begin{figure}[tb]
\centering
\includegraphics[width=\columnwidth,trim= 00 10 00 0]{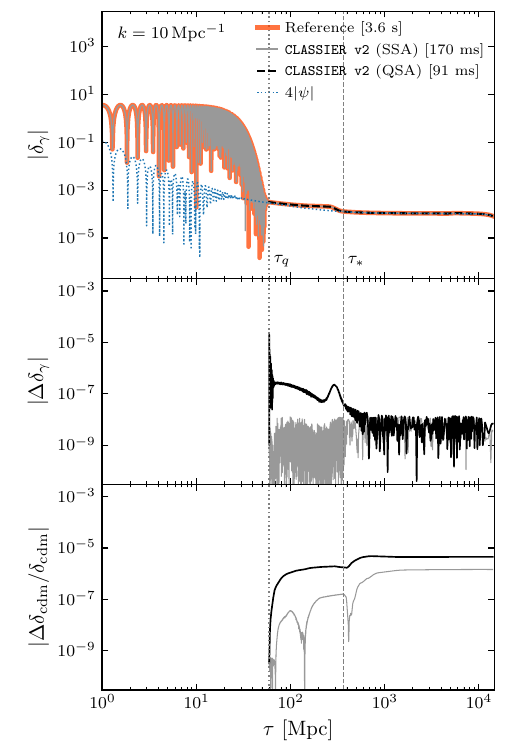}
\caption{Photon quasi-steady-state approximation (QSA) for the mode $k=10\,{\rm Mpc}^{-1}$. Top: $|\delta_\gamma|$ from two \texttt{CLASSIER v2} runs, in which the photon IE is replaced either by the QSA from $\tau_q$ (black dashed) or by the photon SSA from $\tau_*$ (gray), from the reference (orange), and $4|\psi|$ (blue dotted). The reference is \texttt{CLASSIER v2} with the photon IE advanced to the present time. The SSAs for neutrinos are used in all three runs. Middle and bottom: difference from the reference in $\delta_\gamma$ and the relative difference in $\delta_{\rm cdm}$. Vertical lines: $\tau_q$ (dotted) and $\tau_*$ (dashed).}
\label{fig:qsa}
\end{figure}

Figure~\ref{fig:qsa} shows the QSA for the mode $k=10\,{\rm Mpc}^{-1}$. By $\tau_q\approx60\,$Mpc the acoustic oscillation of $\delta_\gamma$ has decayed, and the solution follows the quasi-steady state, which approaches $-4\psi$. The relative error in $\delta_{\rm cdm}$ induced by the QSA stays below $10^{-5}$ at all times, and the time to evolve this mode drops from 170 to 91~ms, less than the 122~ms of \texttt{CLASS} with its default settings. We checked that with the QSA, $P(k)$ agrees with the run without it to $\mathcal{O}(10^{-5})$ at all $k$ up to $100\,{\rm Mpc}^{-1}$. The runtime gain from the QSA increases with $k$, to more than a factor of four at $k=100\,{\rm Mpc}^{-1}$.

\begin{figure*}[tb]
\centering
\includegraphics[width=\textwidth,trim= 00 10 00 10]{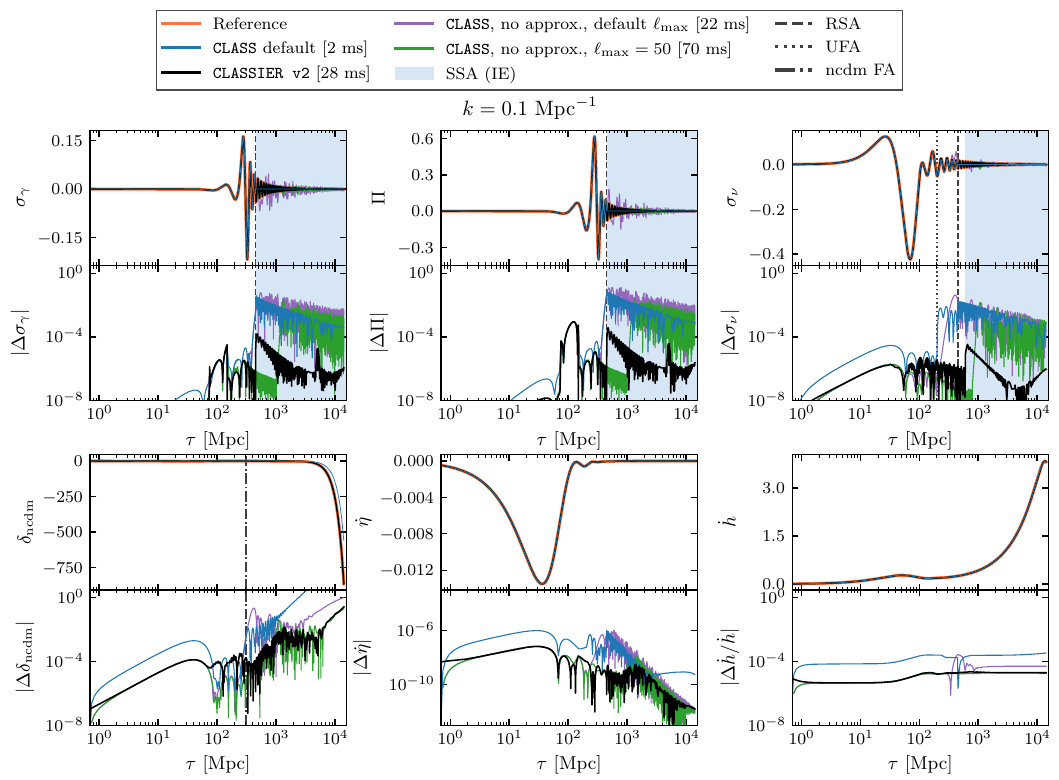}
\caption{Evolution of $k=0.1\,{\rm Mpc}^{-1}$ mode. For each, the upper panel shows its value and the lower panel its absolute difference from the reference, relative for $\dot h$. Runs: \texttt{CLASS} with its default settings (blue), \texttt{CLASS} without late-time approximations at the default $\ell_{\max}$ (purple: 17 for both kinds of neutrinos, 12 and 10 for the photon temperature and polarization) and with $\ell_{\max}=50$ (green), and \texttt{CLASSIER v2}, with the IEs and the SSAs (black). The reference (orange) is a converged hierarchy without late-time approximations (Sec.~\ref{sec:pert}). The numbers in brackets are the time to evolve this mode. Blue shading marks the SSA of the IE run, for $\delta_{\rm ncdm}$ from the switch of the first momentum bin. Vertical lines mark where the \texttt{CLASS} default run switches on the radiation-streaming approximation (RSA, dashed), the massless neutrino fluid approximation (UFA, dotted) and the massive neutrino fluid approximation (ncdm FA, dash-dotted).}
\label{fig:pert}
\end{figure*}

\begin{figure*}[tb]
\centering
\includegraphics[width=\textwidth,trim= 00 10 00 10]{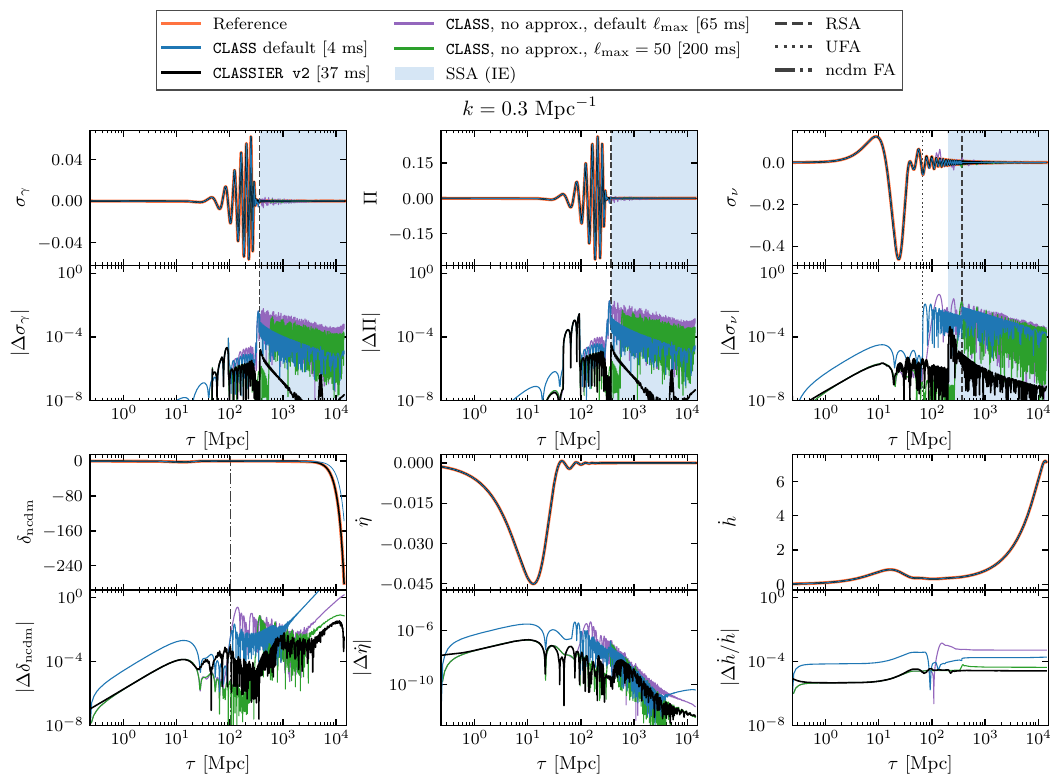}
\caption{As Fig.~\ref{fig:pert}, for $k=0.3\,{\rm Mpc}^{-1}$.}
\label{fig:pert03}
\end{figure*}

\begin{figure*}[tb]
\centering
\includegraphics[width=\textwidth,trim= 00 10 00 10]{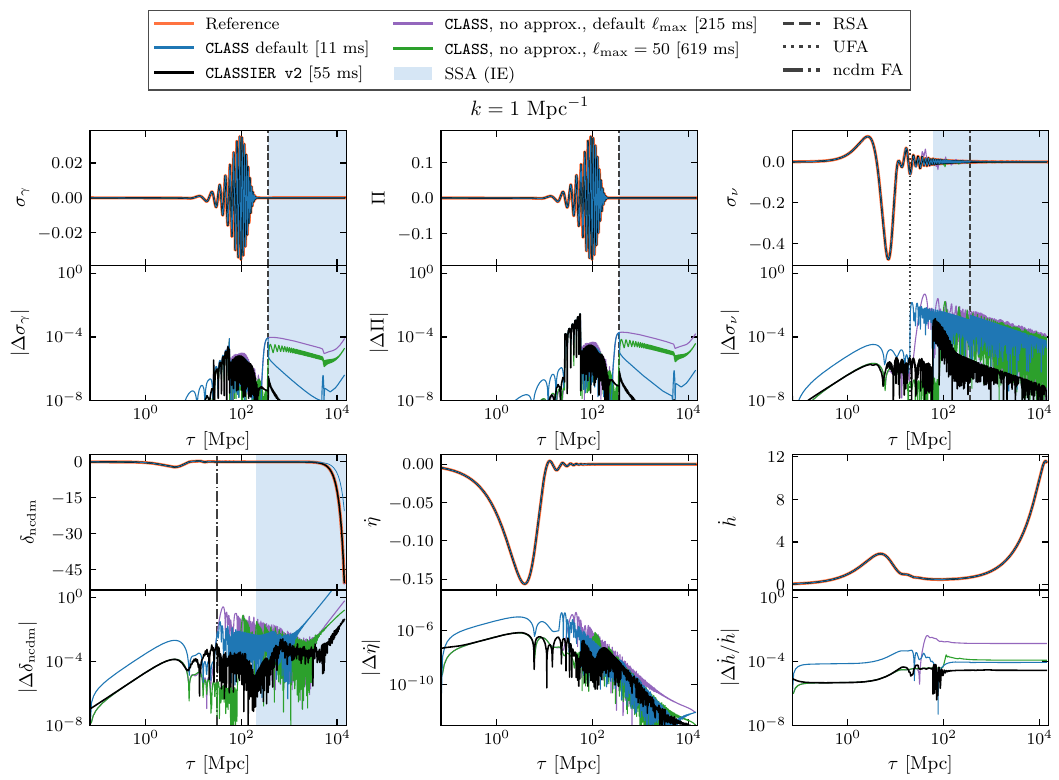}
\caption{As Fig.~\ref{fig:pert}, for $k=1\,{\rm Mpc}^{-1}$.}
\label{fig:pert1}
\end{figure*}

\begin{figure*}[tb]
\centering
\includegraphics[width=\textwidth,trim= 00 10 00 10]{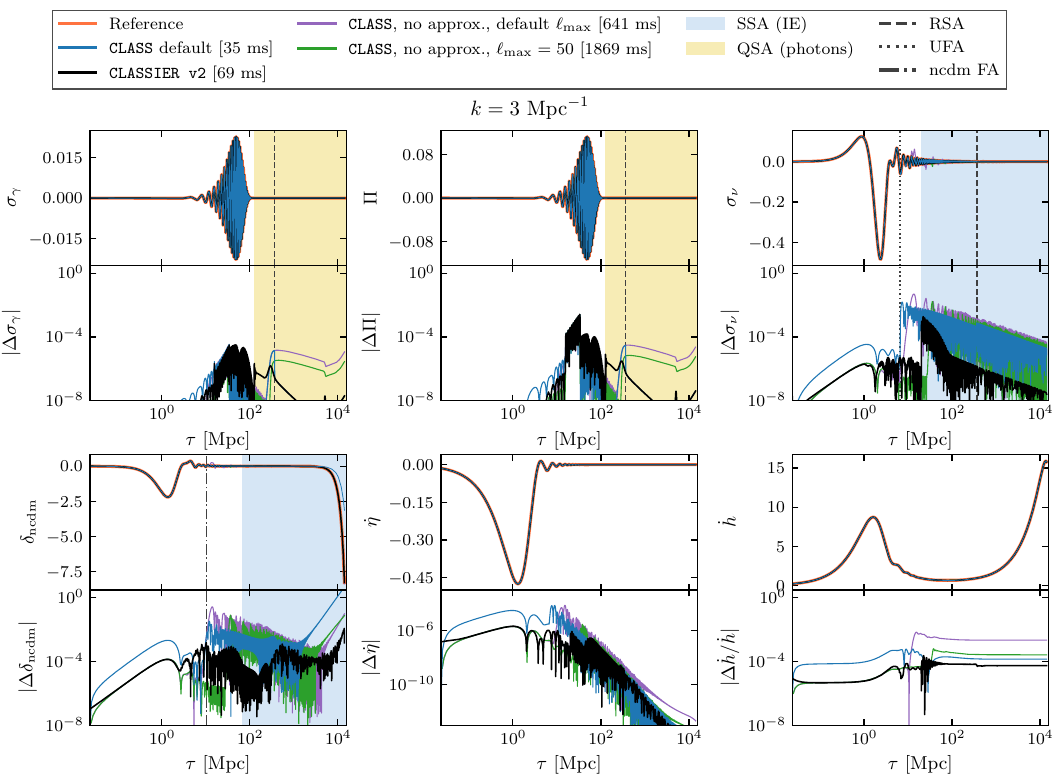}
\caption{As Fig.~\ref{fig:pert}, for $k=3\,{\rm Mpc}^{-1}$. Yellow shading marks the quasi-steady-state approximation for photons in the IE run (Sec.~\ref{sec:qsa}), which replaces the photon IE once Silk damping has erased the free acoustic oscillation, here from $\tau=126\,{\rm Mpc}$.}
\label{fig:pert3}
\end{figure*}

\section{Accuracy and cost}
\label{sec:results}

We implemented the method of Secs.~\ref{sec:method} and~\ref{sec:approx} in \texttt{CLASSIER v2}, a new version of \texttt{CLASSIER}~\cite{Lee:2025classier}, based on \texttt{CLASS~v3.4.5}~\cite{Lesgourgues:2011re,Blas:2011rf}, the latest release at the time of writing. It treats scalar modes in the synchronous and Newtonian gauges. In this Section we test its accuracy and cost, first for individual modes (Sec.~\ref{sec:pert}) and then for the spectra (Sec.~\ref{sec:obs}). All results in this Section are for a Planck-like cosmology with one massive neutrino of 0.06~eV and two massless neutrinos, in synchronous gauge. The photon and massless neutrino IEs are still evaluated in Newtonian gauge, with the sources obtained by a gauge transformation (App.~\ref{app:sync}). Each of the three IEs can be switched on independently. With all of them off, the code reproduces the output of \texttt{CLASS~v3.4.5}. For $k\le0.05\,{\rm Mpc}^{-1}$ the massive neutrinos use a short Boltzmann hierarchy ($\ell_{\max}=17$) instead of the IE, since there a short hierarchy is accurate and cheaper.

The new parameters of \texttt{CLASSIER v2} are listed in App.~\ref{app:params} with their default values, which are used in all \texttt{CLASSIER v2} runs below unless stated otherwise.

\subsection{Perturbations}
\label{sec:pert}

Figures~\ref{fig:pert}--\ref{fig:pert3} show the evolution of $\sg$, $\Pi$, $\snu$, the massive neutrino density contrast $\delta_{\rm ncdm}$ and the metric derivatives $\dot h$ and $\dot\eta$ at $k=0.1$, 0.3, 1 and $3\,{\rm Mpc}^{-1}$, for four settings of the code. The first (blue) is \texttt{CLASS} with its default settings. These include the radiation-streaming approximation for photons and massless neutrinos~\cite{Blas:2011rf} and the fluid approximations for massless and massive neutrinos~\cite{Blas:2011rf,Lesgourgues:2011rh}. The second (purple) is the hierarchy without these late-time approximations, at the default $\ell_{\max}$ (12 for the photon temperature, 10 for the polarization, 17 for both kinds of neutrinos), with eight momentum bins (\texttt{tol\_ncdm\_synchronous}~$=10^{-4}$) instead of the five of the default run.\footnote{Five bins suffice with the fluid approximation, which at late times uses only background quantities, but not when every bin is evolved to today. For the Planck-like cosmology assumed here, the error from the momentum sampling with eight bins is about $10^{-4}$ or less in $C_\ell$ and $P(k)$.} The third (green) is the same with $\ell_{\max}=50$ for all species. The fourth (black) is \texttt{CLASSIER v2} with its default settings, which use the three IEs with their SSAs and also eight momentum bins. The reference (orange) is a hierarchy without late-time approximations whose $\ell_{\max}$ is large enough that the power reflected at $\ell_{\max}$ does not return to the low multipoles before today.


\begin{figure}[tb]
\centering
\includegraphics[width=\columnwidth,trim= 00 10 00 0]{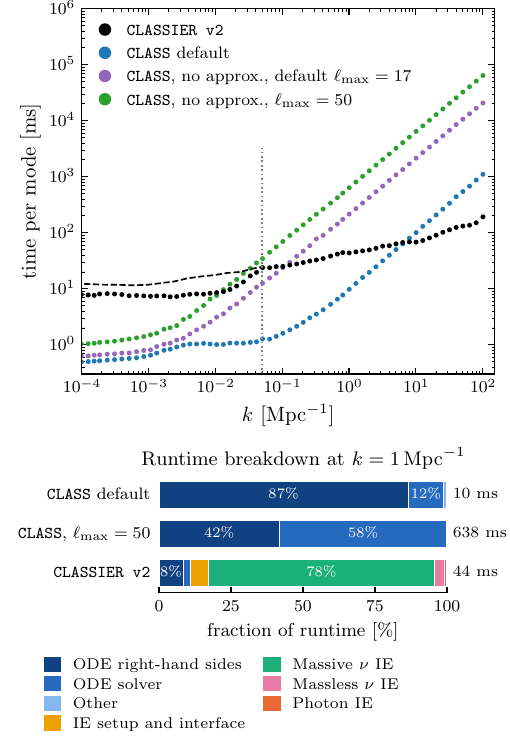}
\caption{Upper panel: Time to evolve one mode on one thread (best of three runs) against $k$, up to $k=100\,{\rm Mpc}^{-1}$, in synchronous gauge. About ten modes per decade in $k$ are shown. Runs as in Fig.~\ref{fig:pert}: \texttt{CLASSIER v2} (black), \texttt{CLASS} with its default settings (blue), and \texttt{CLASS} without late-time approximations at the default $\ell_{\max}$ (purple) and with $\ell_{\max}=50$ (green), both with eight momentum bins. Dashed: \texttt{CLASSIER v2} with the massive neutrino IE also below $k=0.05\,{\rm Mpc}^{-1}$ (dotted line), where the default uses a short hierarchy, as the median over bins of $k$. Lower panel: runtime breakdown of the mode $k=1\,{\rm Mpc}^{-1}$, with the time per mode at the right. The ODE right-hand sides are the evaluations of the time derivatives of the evolved variables, and the ODE solver is the integrator itself (step control and linear algebra).}
\label{fig:modetime}
\end{figure}

For photons and massless neutrinos, the IEs follow $\sg$, $\Pi$, and $\snu$ more accurately than all three hierarchy runs, at all four wavenumbers. The default run does not follow these variables at late times, because the radiation-streaming approximation sets them to zero, which has little effect on the observables. Without the late-time approximations, the hierarchies are accurate until the power reflected at $\ell_{\max}$ returns to the low multipoles. A larger $\ell_{\max}$ delays this return but does not remove it, whereas the IEs have no $\ell_{\max}$. The small error in $\Pi$ that all runs share at the end of tight coupling comes from the earlier end of tight coupling in the reference.

For massive neutrinos, the IE follows $\delta_{\rm ncdm}$ more accurately than the hierarchy with $\ell_{\max}=50$ at $k\ge0.3\,{\rm Mpc}^{-1}$ and as accurately at $k=0.1\,{\rm Mpc}^{-1}$. The fluid approximation of the default run gives an error of tens of percent in $\delta_{\rm ncdm}$ today. Without it, the hierarchy becomes more accurate as $\ell_{\max}$ is raised. The metric is reproduced by the IE run more accurately than by the two runs at the default $\ell_{\max}$.

The time to evolve one mode is given in the legends. The default run is the cheapest, because of its late-time approximations. The IE run is slower, but its cost grows more slowly with $k$. It takes about 20 times as long as the default run at $k=0.1\,{\rm Mpc}^{-1}$, and only twice as long at $k=3\,{\rm Mpc}^{-1}$. The cost of the hierarchies without approximations grows faster with $k$.

Figure~\ref{fig:modetime} shows the time per mode as a function of $k$, up to $k=100\,{\rm Mpc}^{-1}$. Without the late-time approximations, the cost of the hierarchies grows in proportion to $k$ above $k\simeq0.05\,{\rm Mpc}^{-1}$. Even with them, the cost of the default run grows in proportion to $k$ above $k\simeq1\,{\rm Mpc}^{-1}$. This is because the fluid approximations for massless and massive neutrinos still oscillate, and the number of oscillations to resolve grows in proportion to $k$. The SSAs of \texttt{CLASSIER v2} avoid this. The QSA for photons (Sec.~\ref{sec:qsa}) is effective only together with them, so it would gain little in \texttt{CLASS} by itself. With the IEs, the SSAs and the QSA, the cost of \texttt{CLASSIER v2} grows much more slowly, so the code becomes more efficient than the hierarchies toward smaller scales. Above $k\simeq8\,{\rm Mpc}^{-1}$ it is cheaper even than the default run, by a factor of about six at $k=100\,{\rm Mpc}^{-1}$.\footnote{Compared with the first version of \texttt{CLASSIER}~\cite{Lee:2025classier}, which obtains only the massive neutrinos from an IE and iterates it with the rest of the system, \texttt{CLASSIER v2} is two to four times faster per mode up to $k=10\,{\rm Mpc}^{-1}$ and about ten times faster at $k=100\,{\rm Mpc}^{-1}$, even with one iteration in the first version.} Below $k=0.05\,{\rm Mpc}^{-1}$, where the massive neutrinos are evolved with the short hierarchy, the massive neutrino IE (dashed line) would make a mode about twice as expensive, without a gain in accuracy.

The lower panel of Fig.~\ref{fig:modetime} shows how the time of the mode $k=1\,{\rm Mpc}^{-1}$ is distributed. In \texttt{CLASS} without the late-time approximations, the time is spent in evaluating the right-hand sides of the ODEs (about 270~ms) and in the ODE solver, which controls the step size and solves the linear systems (about 370~ms). In \texttt{CLASSIER v2} they take about 4 and 1~ms, because the IEs remove the multipoles from the ODE system. Instead, 80\% of the time is spent in the massive neutrino IE, and the photon and massless neutrino IEs take 1\% and 3\%. Unlike the other two IEs, which are solved once per node, the massive neutrino IE is evaluated each time the Einstein equations are, about 30 times per node at this $k$, because the metric at that time enters the contribution of the newest interval (App.~\ref{app:newest}). Each evaluation also covers all eight momentum bins.

\subsection{Spectra}
\label{sec:obs}

\begin{figure*}[tb]
\centering
\includegraphics[width=\textwidth]{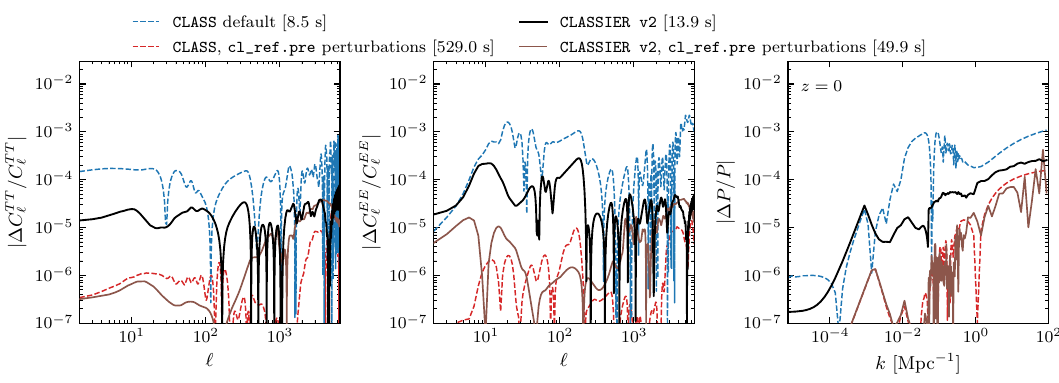}
\caption{Relative error of the lensed CMB temperature (left) and $E$-mode polarization (middle) spectra and of the linear matter power spectrum at $z=0$ (right), for a Planck-like cosmology with one massive neutrino of 0.06~eV. Runs: \texttt{CLASS} with its default settings (blue, dashed), \texttt{CLASSIER v2} with its default settings (black), and both codes with the perturbation evolution settings of \texttt{cl\_ref.pre} (red, dashed, and brown). For \texttt{CLASSIER v2} these are the same settings, with the photon and massless neutrino SSAs switched on at the triggers of the radiation-streaming approximation of that file and the massive neutrino SSA switched off. The reference, a converged, high-precision hierarchy, differs from \texttt{CLASS} only in the perturbation evolution. In all runs the sampling in $k$, $\ell$ and time, the transfer functions and the lensing are at the \texttt{CLASS} defaults. The numbers in brackets are the times of one run that computes both $C_\ell$ and $P(k)$, on one thread (best of three, one run for \texttt{CLASS} with \texttt{cl\_ref.pre} perturbations).}
\label{fig:obs}
\end{figure*}

We now turn from individual modes to the observables. Figure~\ref{fig:obs} shows the relative errors of both codes in the lensed TT and EE spectra up to $\ell=6500$ and in $P(k)$ up to $k=100\,{\rm Mpc}^{-1}$. The reference is a converged, high-precision hierarchy.
With the default settings of both codes, the maximum relative errors are $\mathcal O(10^{-3})$ for \texttt{CLASS} and $\mathcal O(10^{-4})$ for \texttt{CLASSIER v2}, in both $C_\ell$ and $P(k)$. That is, \texttt{CLASSIER v2} is about an order of magnitude more accurate, while taking only about 1.6 times as long (14~s against 8.5~s on one thread, for both spectra). When we use the perturbation evolution settings of the high-precision file of \texttt{CLASS}, \texttt{cl\_ref.pre}, the two codes become comparably accurate, with maximum relative errors of $\mathcal O(10^{-5})$ in $C_\ell$ and $\mathcal O(10^{-4})$ in $P(k)$. In this case, however, \texttt{CLASSIER v2} is ten times faster (50~s against 529~s), because the IEs replace the long hierarchies with a few equations per mode, and because the free-streaming oscillations at late times are described by the SSA instead of being integrated. While we compare the codes for one cosmology, the accuracy of \texttt{CLASSIER v2} holds for other cosmological parameters as well. Its precision parameters are thresholds on dimensionless quantities, such as $k\tau$ and $\kd\tau$, so the nodes and switch times adapt to the cosmology. We found errors of the same order also for neutrino masses up to 1~eV, for three massive neutrinos, and for the $\Lambda$CDM parameters varied well beyond their Planck uncertainties, as expected.

\begin{figure*}[tb]
\centering
\includegraphics[width=\textwidth]{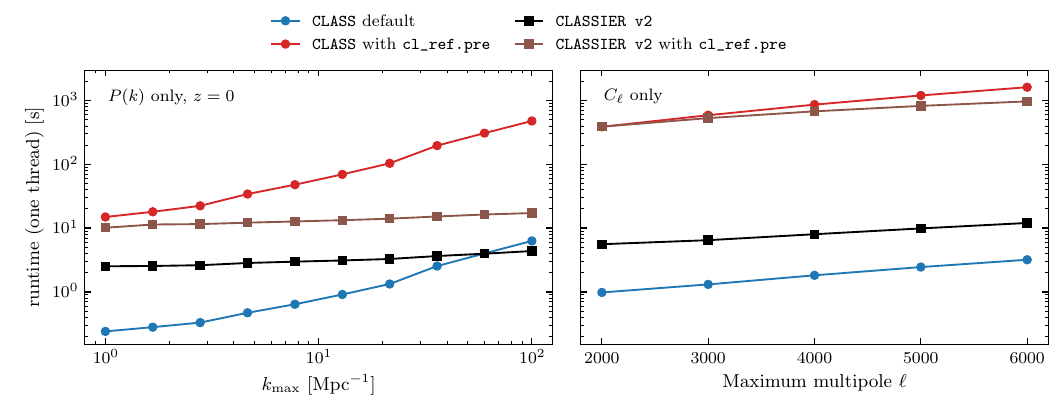}
\caption{Run time on one thread (one run per point) of \texttt{CLASS} and \texttt{CLASSIER v2}, each with its default settings and with the whole of \texttt{cl\_ref.pre}. Left: runs that compute only the linear matter power spectrum at $z=0$, against its maximum wavenumber $k_{\max}$. Right: runs that compute only the lensed CMB spectra (TT, EE and TE), against their maximum multipole.}
\label{fig:scan}
\end{figure*}

The run times above are for spectra up to $\ell=6500$ and $k=100\,{\rm Mpc}^{-1}$. Figure~\ref{fig:scan} shows how they change with the largest wavenumber $k_{\max}$ of $P(k)$ and the largest multipole of the CMB spectra. For $P(k)$, the run time of \texttt{CLASS} grows with $k_{\max}$, while that of \texttt{CLASSIER v2} hardly changes, in line with the slow growth of its time per mode (Fig.~\ref{fig:modetime}). Again, this relies on the QSA. At small $k_{\max}$, \texttt{CLASSIER v2} is not more efficient than the default \texttt{CLASS}, which replaces the hierarchies of all three species with inexpensive late-time approximations. Above $k_{\max}\simeq60\,{\rm Mpc}^{-1}$, however, \texttt{CLASSIER v2} is faster. When high precision is required (\texttt{cl\_ref.pre}), \texttt{CLASSIER v2} is faster at all $k_{\max}$, by up to a factor of about 30. For the CMB spectra the gain is smaller, since they need mostly small wavenumbers, where the IEs save little per mode. With the default settings \texttt{CLASSIER v2} takes four to six times as long as \texttt{CLASS}, and with \texttt{cl\_ref.pre} the two codes take about the same time, \texttt{CLASSIER v2} being up to 1.7 times faster when the spectra extend to high angular multipoles.
\section{Conclusions}
\label{sec:concl}

We have presented a method that evolves the linear perturbations of photons, massless neutrinos and massive neutrinos without their Boltzmann hierarchies. For photons and massless neutrinos, the density and velocity are still evolved as ODEs, and only the shear and, for photons, $\Pi$ are obtained from integral equations. For massive neutrinos, the density, velocity and shear of each momentum bin are all obtained from integral equations. These are advanced in time together with the ODEs and the Einstein equations. All the integral equations take one general form, an integral of their sources over the past against a free-streaming kernel, and the species differ only in the quadrature and in how the IE variables at the newest node are obtained.

The method rests on the separation of the kernel. {At large arguments we write it as a sum of terms, each the product of a function of the current time and a function of the earlier time, with the inverse powers of the argument approximated by sums of exponentials. The contribution of the distant past is then carried by several tens of accumulators that are updated at each step. The cost of a step no longer grows with the length of the history. The integral equations are solved node by node, without iterating over the whole history, and they have no truncation error. At late times, the small-scale approximation, which we extend here to all three species, removes the need to advance the integral equations. Unlike the radiation-streaming approximation of \texttt{CLASS}, it preserves the oscillations from free streaming. In addition, we have introduced a quasi-steady-state approximation for photons at $k>1\,{\rm Mpc}^{-1}$, which replaces the integral equation once Silk damping has erased the acoustic oscillation. With it, the calculation extends to much higher wavenumbers at little extra cost.

We have implemented the method in \texttt{CLASSIER v2}, based on \texttt{CLASS~v3.4.5}, keeping the structure and interface of \texttt{CLASS} so that the code can be used in existing \texttt{CLASS}-based workflows. For individual modes, the integral equations follow a converged hierarchy at least as closely as hierarchies with $\ell_{\max}=50$, and the cost per mode grows only slowly with $k$. For the observables, \texttt{CLASSIER v2} with its default settings reaches maximum relative errors of $\mathcal O(10^{-4})$ in both the CMB spectra and $P(k)$, being about an order of magnitude more accurate than \texttt{CLASS} with its default settings at about 1.6 times the run time for a run that computes both, up to $\ell=6500$ and $k=100\,{\rm Mpc}^{-1}$. With high-precision settings, the two codes are comparably accurate and \texttt{CLASSIER v2} is ten times faster. Since the cost per mode grows so slowly, the run time for $P(k)$ hardly grows with $k_{\max}$. Above $k_{\max}\simeq60\,{\rm Mpc}^{-1}$ \texttt{CLASSIER v2} is faster than \texttt{CLASS} even at the default settings, and with high-precision settings it is faster at all $k_{\max}$, by up to a factor of about 30.

The integral equations are less advantageous at small wavenumbers, where a short hierarchy evolved to the present time without late-time approximations is inexpensive. For massive neutrinos it is also as accurate as the integral equation, hence \texttt{CLASSIER v2} uses it at $k\le0.05\,{\rm Mpc}^{-1}$. The integral equations and the hierarchies are therefore complementary. We have made each integral equation in \texttt{CLASSIER v2} switchable independently, so that either approach can be used for each species.

The integral equations offer an alternative route to high-precision predictions at lower cost, for $\Lambda$CDM and beyond. Since the cost per mode depends only weakly on the wavenumber, the method is particularly suited to applications that need the linear evolution at high precision or to small scales. Moreover, the framework is not limited to the species and the setting considered here. It can be applied to any species whose Boltzmann equation can be integrated along the particle trajectories, such as other non-cold relics. It can also be generalized to curved space and to tensor modes, which we defer to future work.

\begin{acknowledgments}

We thank Anna Bencke for useful discussions. This work was supported at Johns Hopkins University by NSF Grant No.\ 2412361 and NASA ATP Grant No.\ 80NSSC24K1226.  NL was supported by the Horizon Fellowship from Johns Hopkins University.

\end{acknowledgments}

\section*{AI Use Disclosure}
The implementation of the integral equations in \texttt{CLASSIER v2} (code development and debugging), the validation and timing runs, the scripts that produce the figures, and drafts of parts of the text were prepared with the assistance of Claude Opus 5.5 (Anthropic), used through Claude Code. The authors directed each step and verified the results, the code against converged Boltzmann hierarchies and the text by revising it throughout. The authors take full responsibility for the content of this paper.

\appendix

\section{Sum of exponentials}
\label{app:soe}

Eq.~\eqref{eq:laplace} is evaluated with a trapezoidal rule with step $\Delta s$ on $s_{\min}\le s\le s_{\max}$ to give Eq.~\eqref{eq:soe}. The limits are chosen so that the omitted tails are smaller than a tolerance $\varepsilon$ relative to $x^{-m}$ for $x_0\le x\le x_{\max}$, with $x_{\max}$ the largest separation of the mode:
\begin{equation}
s_{\min}=\ln\frac{\varepsilon}{x_{\max}}-1,\qquad s_{\max}=\ln\frac{\ln(1/\varepsilon)}{x_0}+1.
\end{equation}
By default, we set $\varepsilon=10^{-4}$ and $\Delta s=0.5$. The number of terms is
\begin{equation}
P\simeq\frac{1}{\Delta s}\left[\ln\frac1\varepsilon+\ln\frac{x_{\max}}{x_0}+\ln\ln\frac1\varepsilon+2\right],
\end{equation}
which grows by $\ln10/\Delta s\simeq5$ per decade in $k$ at $\Delta s=0.5$ (Table~\ref{tab:soe}). The error is determined both by the range of $s$, through the omitted tails, and by the step $\Delta s$, and which of the two dominates depends on $m$. Table~\ref{tab:soe} gives the measured errors, which are the same at every $k$.

\begin{table}[tb]
\caption{Sum of exponentials for $x^{-m}$ at the default settings, for $x_0\le x\le x_{\max}$ with $x_{\max}=k(\tau_0-\tau_{\rm ini})$. Top: number of terms. Bottom: maximum relative error, the same at every $k$.}
\label{tab:soe}
\begin{ruledtabular}
\footnotesize\setlength{\tabcolsep}{2.5pt}
\begin{tabular}{lccccc}
$k$ [Mpc$^{-1}$] & $10^{-3}$ & $10^{-2}$ & 0.1 & 1 & 10\\
$P$ & 32 & 36 & 41 & 45 & 50\\
\hline
$m$ & 1 & 2 & 3 & 4 & 5\\
error & $3\times10^{-5}$ & $6\times10^{-7}$ & $4\times10^{-6}$ & $1.6\times10^{-5}$ & $5\times10^{-5}$\\
\end{tabular}
\end{ruledtabular}
\end{table}

\section{Quadrature}
\label{app:quad}

In this Appendix we derive the quadrature weights of Sec.~\ref{sec:disc}, first for photons and massless neutrinos and then for massive neutrinos.

\subsection{Photons and massless neutrinos}

\begin{figure*}[tb]
\centering
\includegraphics[width=0.97\textwidth]{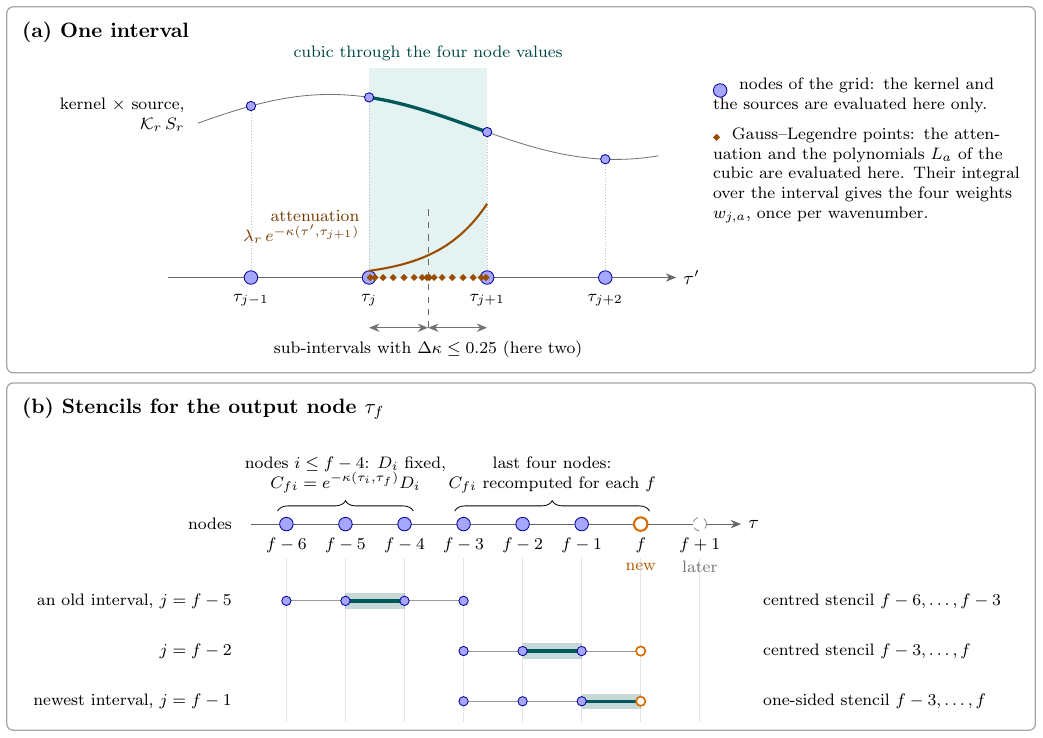}
\caption{Quadrature for photons and massless neutrinos. (a)~One interval between two nodes. The product of the kernel and the source is known at the nodes (circles) and is replaced by the cubic through four of them. It is evaluated at Gauss--Legendre points (diamonds) and integrated against the polynomials of the cubic, which gives the weights $w^{(r)}_{j,a}$ of Eq.~\eqref{eq:weights}, once per wavenumber. (b)~The stencils used when the output node is $\tau_f$. An interval lies in the middle of its stencil, except the newest one, whose stencil is one-sided because node $f+1$ is not yet available. The new node $f$ belongs to the last two stencils. It enters through $\K_r(0)\,S_r(\tau_f)$, which is nonzero only for the photon sources proportional to $\Pi$ (Sec.~\ref{sec:advance}). The coefficients of the nodes $i\le f-4$ have the form of Eq.~\eqref{eq:CD} with $D^{(r)}_i$ fixed. The last four nodes, $f-3,\dots,f$, belong to the stencil of the newest interval, so their coefficients are recomputed at every output node.}
\label{fig:quad}
\end{figure*}

Figure~\ref{fig:quad} illustrates the scheme. We write $\xi_i\equiv\xi(\tau_i)$. Let $I_r(\taup)\equiv\K_r(\xi_f-\xi(\taup))\,S_r(\taup)$ for a fixed output node $f$. On the interval $[\tau_j,\tau_{j+1}]$, $I_r$ is interpolated by the cubic Lagrange polynomial through its values at the four nodes $j-1,\dots,j+2$, which we call the stencil of the interval,
\begin{equation}
I_r(\taup)\simeq\sum_{a=0}^{3}L_a(\taup)\,I_r(\tau_{j-1+a}),\quad\taup\in[\tau_j,\tau_{j+1}],
\end{equation}
with $L_a$ the Lagrange basis polynomials of these nodes. Splitting the optical depth at the upper end of the interval, $\kappa(\taup,\tau_f)=\kappa(\tau_{j+1},\tau_f)+\kappa(\taup,\tau_{j+1})$, gives
\begin{align}
&\int_{\tau_j}^{\tau_{j+1}}\!\dd\taup\,\lambda_r\,e^{-\kappa(\taup,\tau_f)}I_r(\taup)\nonumber\\
&\quad\simeq e^{-\kappa(\tau_{j+1},\tau_f)}\sum_{a=0}^{3}w^{(r)}_{j,a}\,\K_r(\xi_f-\xi_{j-1+a})\,S_r(\tau_{j-1+a}),
\label{eq:kw3}
\end{align}
\begin{equation}
w^{(r)}_{j,a}=\int_{\tau_j}^{\tau_{j+1}}\!\dd\taup\,L_a(\taup)\,\lambda_r(\taup)\,e^{-\kappa(\taup,\tau_{j+1})} .
\label{eq:weights}
\end{equation}
Here the only approximation is the interpolation of $I_r$. The weights do not depend on the output time, on the sources or on the kernel, and are computed once per wavenumber by Gauss--Legendre quadrature in $\taup$. Each interval is divided into as many sub-intervals as needed to keep $\Delta\kappa\le0.25$ [Fig.~\ref{fig:quad}(a)]. For massless neutrinos, Eq.~\eqref{eq:weights} reduces to $\int L_a\,\dd\taup$. The newest interval, $[\tau_{f-1},\tau_f]$, uses the nodes $f-3,\dots,f$, since node $f+1$ is not yet available. For this interval the nodes $j-1+a$ in Eq.~\eqref{eq:kw3} become $j-2+a$.\footnote{The sum over the recent nodes is evaluated again at every output node in any case, because the argument of the kernel changes with the output node. An interval is the newest one, with this one-sided stencil, only at the first output node that includes it. From the next output node onwards it uses its centred stencil.} Summing Eq.~\eqref{eq:kw3} over the intervals and collecting the terms of each node gives Eq.~\eqref{eq:discrete}. The coefficient $C^{(r)}_{fi}$ of node $i$ is the sum of its weights in the intervals whose stencils contain it. For nodes $i\le f-4$ these are the four intervals $j=i-2,\dots,i+1$, and
\begin{align}
C^{(r)}_{fi}&=\sum_{j=i-2}^{i+1}e^{-\kappa(\tau_{j+1},\tau_f)}\,w^{(r)}_{j,\,i-j+1}=e^{-\kappa(\tau_i,\tau_f)}\,D^{(r)}_i,\nonumber\\
D^{(r)}_i&\equiv\sum_{j=i-2}^{i+1}e^{-\kappa(\tau_{j+1},\tau_i)}\,w^{(r)}_{j,\,i-j+1},
\label{eq:CD}
\end{align}
which is Eq.~\eqref{eq:Csep}. Since $D^{(r)}_i$ does not depend on $f$, these nodes can be passed to the accumulators.

The last four nodes, $f-3,\dots,f$, belong to the stencil of the newest interval, so their coefficients are recomputed at every output node. They always lie in the recent past and never enter the accumulators. Of these, the newest node, $i=f$, belongs to the stencils of the last two intervals, $j=f-2$ (centered) and $j=f-1$ (newest), and its coefficient is the sum of its two weights,
\begin{align}
C^{(r)}_{ff}&=e^{-\kappa(\tau_{f-1},\tau_f)}\,w^{(r)}_{f-2,3}+w^{(r)}_{f-1,3}\,.
\label{eq:Cff}
\end{align}
For the scattering sources, $\lambda_r=\kd$, this is the coefficient $w$ of Eq.~\eqref{eq:newest}.

The node spacing is $h=\min(c_k/k,\,c_t\tau)$. By default, for photons $c_k=0.3$, which gives about 20 nodes per period of the kernel, and $c_t=0.002$ for $\tau<3\tau_{\rm rec}$, where $\tau_{\rm rec}$ is the conformal time of recombination, rising smoothly to $c_t=0.006$ at $6\tau_{\rm rec}$. For massless neutrinos $c_k=0.2$ and $c_t=0.02$. Because the cubic interpolates the product of the kernel and the source, the error scales as $c_k^4$ or $c_t^4$, whichever sets the spacing. This scheme generalizes the weights of Ref.~\cite{Kamionkowski:2021njk}, which are linear in the optical depth, to cubic order.

\subsection{Massive neutrinos}

\begin{figure*}[tb]
\centering
\includegraphics[width=\textwidth]{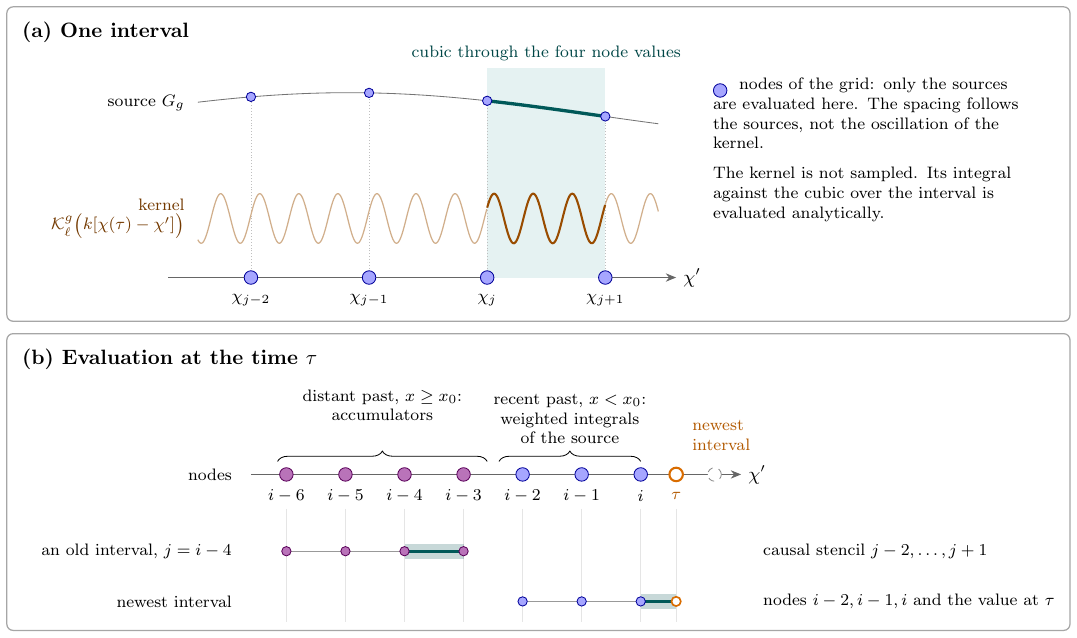}
\caption{Quadrature for massive neutrinos, drawn as in Fig.~\ref{fig:quad}. (a)~One interval between two nodes. Only the source is taken at the nodes (circles) and replaced by the cubic through four of them. The kernel oscillates within the interval. It is not sampled: its integral against the cubic over the interval is evaluated analytically, so the node spacing follows the source and not the oscillation. (b)~The pieces of the integral for an evaluation at the time $\tau$. The stencil of an old interval contains no node later than the end of the interval. Intervals in the distant past contribute to the accumulators, and those in the recent past to the weighted integrals of the source. The newest interval runs from the last node to $\tau$, and its cubic passes through the value of the source at $\tau$, which is not yet known.}
\label{fig:quadmnu}
\end{figure*}

For massive neutrinos, we interpolate only the sources, by a cubic in $\chi$ on each interval, and integrate the kernel against it analytically (Fig.~\ref{fig:quadmnu}). The nodes then need not resolve the oscillation of the kernel, which differs between momentum bins and, for a non-relativistic bin, may never be removed by the small-scale approximation (Sec.~\ref{sec:ssa}). The spacing is $h=c_t\tau$, by default with $c_t=0.08$ before $k\tau=30$ and $0.04$ after.

Since the source is not known at the output node, a completed interval uses only nodes up to its own end (Fig.~\ref{fig:quadmnu}b). The contribution of a completed interval then involves known sources only. It is computed once and added to the accumulators or to the weighted integrals described below. Only the newest interval involves the unknown source, and it requires the local iteration of Sec.~\ref{sec:advance}.

At a time $\tau$ the integral over the past then consists of three pieces (Fig.~\ref{fig:quadmnu}b): the completed intervals in the distant past and in the recent past, split at $x=x_0$ as in Sec.~\ref{sec:sep}, and the newest interval, from the last node $\chi_i$ to $\chi(\tau)$. In the distant past the kernel is the sum of exponentials of Eq.~\eqref{eq:separated}, $\K^g_\ell(x)\simeq{\rm Re}\sum_pc^{\ell g}_p\,e^{(\ii-a_p)x}$. The weights $E^{(p)}_{j,b}$ of Eq.~\eqref{eq:mnuweights} are then integrals of an exponential times a cubic, which we evaluate analytically. Each completed interval adds its term to the accumulators of Eq.~\eqref{eq:accmnu}, which are advanced as in Sec.~\ref{sec:sep}. In the recent past the kernel is replaced by its Taylor expansion up to $x^{20}$. This piece then reduces to the sums $\sum_{j\in{\rm near}}\sum_bG_g(\chi_b)\int_{\chi_j}^{\chi_{j+1}}L_{j,b}(\chi')\,(\chi_i-\chi')^n\,\dd\chi'$, whose integrals are evaluated analytically. These sums are not recomputed at each node. When the last node advances, they are re-expanded about it, the newly completed interval is added and the intervals that have left the recent past are removed, so that its cost does not depend on the number of nodes in the recent past. When $k[\chi(\tau)-\chi_i]\ge x_0$, every completed interval lies in the distant past. For this case we also keep accumulators that include the recent intervals, updated when a node is added, so that the integral over the past is a single sum of $P$ terms. This happens at high $k$, where one interval can be longer than $x_0/k$, and for every bin after its SSA switch, where the sum no longer changes and is tabulated (App.~\ref{app:ssa}).

The newest interval, of length $\Delta\chi=\chi(\tau)-\chi_i$, is integrated in $s=\chi(\tau)-\chi'$. Its cubic passes through the nodes $i-2$, $i-1$, $i$ and through $\tau$, at $s_{i-2}$, $s_{i-1}$, $s_i$ and $0$, where $s_n=\chi(\tau)-\chi_n$. With the Lagrange polynomials $L_b(s)=\sum_{m=0}^{3}c_{b,m}s^m$, Eq.~\eqref{eq:mnuweights} gives its weights in Eq.~\eqref{eq:nearfarmnu} as
\begin{equation}
\begin{split}
W^{\ell g}_{i,b}&=\int_0^{\Delta\chi}\!\dd s\,L_b(s)\,\K^g_\ell(ks)\\
&=\sum_{m=0}^{3}c_{b,m}\,k^{-m-1}\,\mathcal{I}^{\ell g}_m(k\Delta\chi),
\end{split}
\label{eq:newestint}
\end{equation}
for $b=i-2,\,i-1,\,i$ and $\tau$, where $\mathcal{I}^{\ell g}_m(u)=\int_0^{u}x^m\K^g_\ell(x)\,\dd x$. For $u\le x_0$ this integral follows from the Taylor expansion of the kernel, and beyond $x_0$ from the closed-form antiderivatives of $x^m\K^g_\ell$. The weights of the three nodes multiply known sources and belong to the history $\Psi_{\ell,\rm hist}$ of Sec.~\ref{sec:advance}. The weight of $\tau$ gives the term $\sum_gH_{\ell g}S_g(\tau)$, with $H_{\ell g}=(\epsilon/q)\,W^{\ell g}_{i,\tau}$, which is closed by the local iteration. With an implicit integrator, $\tau$ may lie several nodes beyond the last node.

\section{The newest node}
\label{app:newest}

\emph{Photons.} At zero separation $R_2(x)=-1/5$ in Eq.~\eqref{eq:losphotons} and $9j_2(x)/x^2\to3/5$ in Eq.~\eqref{eq:gPi}. With $w\equiv C^{(r)}_{ff}$ for the scattering sources, the two IEs become
\begin{subequations}
\begin{align}
\sg(\tau_f)&=\sigma_{\gamma,\rm hist}(\tau_f)+\frac{w}{20}\,\Pi(\tau_f),\\
\Pi(\tau_f)&=2\sg(\tau_f)+\Pi_{\rm hist}(\tau_f)+\frac{3w}{5}\,\Pi(\tau_f),
\end{align}
\end{subequations}
which combine to give Eq.~\eqref{eq:newest}. The solution exists if $1-0.7\,w\neq0$, which holds for any node spacing and opacity since $w<1$.\footnote{For the linear weights of Ref.~\cite{Kamionkowski:2021njk} one has $0\le w<1$. For the cubic weights $w$ can be negative, but it is still smaller than one. In Eq.~\eqref{eq:Cff}, $L_f(\taup)=\prod_{m=f-3}^{f-1}(\taup-\tau_m)/(\tau_f-\tau_m)$. On the newest interval each factor lies between 0 and 1, and on the interval before it $L_f\le0$. Hence $w\le\int_{\tau_{f-1}}^{\tau_f}\dd\taup\,\kd\,e^{-\kappa(\taup,\tau_f)}=1-e^{-\kappa(\tau_{f-1},\tau_f)}<1$, so that $1-0.7\,w>0.3$.} In the tight-coupling limit Eqs.~\eqref{eq:losphotons} (for $\ell=2$) and~\eqref{eq:gPi} reduce to $\Pi=5\sg$ and to the first-order tight-coupling shear.

\emph{Massive neutrinos.} At the time $\tau$ at which the moments are needed, the newest interval (App.~\ref{app:quad}) gives
\begin{equation}
\Psi_\ell(q,\tau)=\Psi_{\ell,\rm hist}(q,\tau)+\sum_{g}H_{\ell g}(q,\tau)\,S_g(\tau),
\end{equation}
where $S_g$ are the two metric sources of Eq.~\eqref{eq:mnuie}, and the history $\Psi_{\ell,\rm hist}$ and the weights $H_{\ell g}$ depend only on earlier nodes and are computed once. The metric at $\tau$ in turn follows from the Einstein equations, which contain these moments. This loop is closed by iterating at every evaluation of the Einstein equations. Each \emph{local iteration} computes the moments of all momentum bins with the metric sources of the previous iteration, and then the total stress-energy and the Einstein equations, which give new metric sources. The first iteration uses the metric of the previous evaluation. An iteration costs only a weighted sum per bin and the Einstein equations. We use three iterations (\texttt{ncdm\_ie\_npass}), which remain accurate to $\mathcal{O}(10^{-5})$ even when massive neutrinos make up most of the dark matter. Note that with a single iteration the errors are of order unity and the run is more than an order of magnitude slower. We attribute this to the inconsistency of the metric between successive evaluations, which forces the integrator to take many more steps.

\section{Coupling to the integrator}
\label{app:evolver}

\texttt{CLASS} provides three integrators for the perturbation equations: the implicit multistep integrator \texttt{ndf15} and the explicit Runge--Kutta integrators \texttt{rk} and \texttt{rkdp45}. Since v3.4.3, \texttt{rkdp45} is its default for standard cosmological models. \texttt{CLASSIER v2} uses \texttt{ndf15} instead. With the IEs only about ten ODEs remain, so the Jacobian of an implicit step is inexpensive. Once the SSAs and the QSA have removed the rapid oscillations, \texttt{ndf15} takes steps much longer than $1/k$, also where the equations are stiff. We checked that, with the IEs, a run with \texttt{rk} is more than an order of magnitude slower than \texttt{ndf15}.

The IEs for photons and massless neutrinos are coupled to \texttt{ndf15} as follows. For each step $[\tau,\tau_{\rm new}]$ of the integrator: (1) beyond the last solved node, the IE variables are predicted, from a previous attempt of the step or by extrapolation from the last four solved nodes; (2) when the integrator accepts the step, the IEs are advanced through the nodes inside it using the dense output of the integrator; (3) if the IE variables at those nodes differ from the values used by more than $10^{-5}$ of their running maximum, the step is repeated with the new values as prediction.

The IE for massive neutrinos is evaluated at any time that the integrator asks for, with the newest interval ending at that time (App.~\ref{app:newest}), so it is neither extrapolated nor iterated over steps. If the integrator rejects a step, the sources recorded during it are discarded and the accumulators are restored to their state at its start.

\section{Small-scale approximation}
\label{app:ssa}

Here we provide some details of the implementation of the SSA, working in Newtonian gauge. We denote by $X\equiv\xi(\tau)-\xi(\tau_*)$ the change in $\xi$ since the switch. The antiderivatives $\mathcal J_\ell(x)$ can be written in terms of elementary functions and the sine integral.

\emph{Photons.} For $\ell=0,1,2$ the line-of-sight solution is given by Eq.~(\ref{eq:losphotons}), which has sources $S_0=(\kd\delta_\gamma/4)+\dot\phi$ and $S_1=(\kd\theta_b/k)+k\psi$.
The term $F_{\gamma\ell,\rm early}(\tau)$ is given by the integral in Eq.~(\ref{eq:losphotons}) up to $\tau_*$, multiplied by $E(\tau)\equiv e^{-\kappa(\tau_*,\tau)}$. It is evaluated from the nodes of the IE with the kernels of multipole $\ell$, as described in Sec.~\ref{sec:ssa}. The remainder $F_{\gamma\ell,\rm late}$ follows from the integration by parts of Sec.~\ref{sec:ssa}, with the visibility function included in the integrand, so that the boundary terms at $\tau_*$ carry the factor $E(\tau)$. The second-order term is kept only for $S_1$, which contains a factor $k$, so that it is of the same order as the first-order term of $S_0$. It contains $\dot S_1+\kd S_1$, the derivative of $S_1$ with the visibility function included, where
\begin{equation}
\dot S_1=\frac{\ddot\kappa\,\theta_b+\kd\,\dot\theta_b}{k}+k\dot\phi
\end{equation}
and $\dot\theta_b=-aH\theta_b+c_b^2k^2\delta_b+k^2\psi$ with the drag term dropped, with $c_b$ the baryon sound speed. In $\dot S_1$, $\dot\psi$ is replaced by $\dot\phi$, both at $\tau_*$ and at $\tau$, since $\dot\psi$ is not available in \texttt{CLASS} at the current time. The two differ only through the anisotropic stress. In tests the replacement left the errors unchanged. Making it at both times also makes $F_{\gamma\ell,\rm late}$ vanish at $\tau_*$, so that the SSA is continuous at the switch. Two further approximations are made. Inside $S_0$, $\delta_\gamma$ is replaced by its quasi-steady-state value $\delta_Q=-4\psi-4\kd\,\theta_b/k^2$, and the term in $\Pi$ is dropped from $F_{\gamma\ell,\rm late}$. The error they introduce is negligible. Then $F_{\gamma\ell}=F_{\gamma\ell,\rm early}+F_{\gamma\ell,\rm late}$, $\sg=F_{\gamma2}/2$, and the source of the CMB anisotropies uses $\Pi=F_{\gamma2}+\Pi_{\rm early}$, with $\Pi_{\rm early}$ the part of the integral in Eq.~\eqref{eq:gPi} from before $\tau_*$.

\emph{Massless neutrinos.} The same expressions hold with $\kd=0$ and $E=1$. Here $F_{\nu\ell,\rm early}$ includes the initial-value term.

\emph{Massive neutrinos.} For each momentum bin the integration by parts is done in the distance $\chi$. With $r\equiv\epsilon/q$ and $d\equiv\dd\ln f_0/\dd\ln q$, the sources $G_g$ of Eq.~\eqref{eq:mnuchi} are $G_0=-r\dot\phi$ and $G_1=-kr^2\psi$. Then $\Psi_\ell=\Psi_{\ell,\rm early}+\Psi_{\ell,\rm late}$, where $\Psi_{\ell,\rm late}$ contains the first-order terms of both sources and, as for photons, the second-order term of $G_1$, with $G_1'\equiv\dd G_1/\dd\chi=-kr\big(r^2\dot\phi+\psi\,\dd r^2/\dd\tau\big)$, again with $\dot\psi$ replaced by $\dot\phi$.\footnote{In synchronous-gauge runs the massive neutrino IE uses the synchronous sources (App.~\ref{app:sync}), while $\Psi_{\ell,\rm late}$ is computed with the Newtonian ones. The difference is the gauge shift $\Delta_\ell=\Psi_\ell^N-\Psi_\ell^S$, which is $\Delta_0=d\,aH\alpha$ and $\Delta_1=-d\,rk\alpha/3$ and vanishes for $\ell\ge2$. The synchronous moments are then $\Psi_\ell^S=\Psi^S_{\ell,\rm early}+\sum_{\ell'=0}^{1}U_{\ell\ell'}(X)\,\Delta_{\ell'}^*+\Psi_{\ell,\rm late}-\Delta_\ell$, where $\Delta_{\ell'}^*$ is the shift at $\tau_*$ and the second term is its free streaming. The result is continuous at $\tau_*$ in both gauges.} After the switch the accumulator sum of a bin is $e^{\ii X}$ times a sum of decaying exponentials $e^{-a_pX}$. This sum is tabulated once, so that a bin after the switch costs an interpolation instead of a sum of $P$ terms.

\comment{\emph{Relation to the radiation-streaming approximation.} The local terms of Eq.~\eqref{eq:ssaQ} give, for $\ell=0$,
\begin{equation}
\delta_\gamma=-4\psi-\frac{4\kd\,\theta_b}{k^2}+\frac{2\pi}{k}\Big(s_0+\frac{\dot s_1}{k}\Big).
\end{equation}
The radiation-streaming approximation of \texttt{CLASS}~\cite{Blas:2011rf} sets $\delta_\gamma=-4\phi-4\kd\theta_b/k^2$. It differs in two ways. It sets the neutrino shear to zero, so that $\phi=\psi$, and it omits the last term, which comes from ${\mathcal J}_0(0)$ and is about $4\pi\dot\phi/k$, of the same order as $F_{\gamma1}$. The radiation-streaming approximation also omits the transient and sets $\sg$ and $\Pi$ to zero.}

\emph{Implementation.} The terms of $Y_{\rm late}$ at the current time $\tau$, which we call the local terms, need $\dot\phi$ and $\psi$ at $\tau$, and these depend on the SSA values through the Einstein equations. The Einstein equations are therefore evaluated at least twice, which is sufficient since the feedback is suppressed by $(aH/k)^2\Omega_r$. For photons and massless neutrinos, the oscillating part of the solution, $Y_{\rm early}$ plus the boundary terms at $\tau_*$, has period $2\pi$ in $X$, and with long steps the ODEs would sample it too coarsely. The SSA values that enter the ODEs are therefore the local terms plus $w(X)\,[Y_{\rm early}+\text{boundary terms}]$, where the window $w$ falls smoothly from 1 at $X=50$ to 0 at $X=150$. The sources of the CMB anisotropies and the output always use the full values.

\begin{table*}[tb]
\caption{Main parameters of the IEs in \texttt{CLASSIER v2}, with their default values. The last column gives the Section or Appendix where each is described.}
\label{tab:params}
\begin{ruledtabular}
\footnotesize
\begin{tabular}{llp{0.5\textwidth}l}
Parameter & Default & Meaning & Sec.\\
\hline
\multicolumn{4}{l}{\emph{Integral equations}}\\
\texttt{photon\_ie}, \texttt{ur\_ie}, \texttt{ncdm\_ie} & \texttt{yes} & IEs for photons, massless neutrinos and massive neutrinos & \ref{sec:eqs}\\
\texttt{ncdm\_ie\_k\_hier} & 0.05 & short massive neutrino hierarchy ($\ell_{\max}=17$) instead of the IE for $k\le{}$this (Mpc$^{-1}$) & \ref{sec:results}\\
\texttt{ncdm\_ie\_npass} & 3 & local iterations between the massive neutrino moments and the Einstein equations at each evaluation & \ref{app:newest}\\
\multicolumn{4}{l}{\emph{Node spacing, $h=\min(c_k/k,\,c_t\tau)$}}\\
\texttt{photon\_ie\_c\_k} & 0.3 & photons: $c_k$ & \ref{app:quad}\\
\texttt{photon\_ie\_c\_t} & 0.002 & photons: $c_t$ before $3\tau_{\rm rec}$ & \ref{app:quad}\\
\texttt{photon\_ie\_c\_t\_late} & 0.006 & photons: $c_t$ after $6\tau_{\rm rec}$ & \ref{app:quad}\\
\texttt{ur\_ie\_c\_k} & 0.2 & massless neutrinos: $c_k$ & \ref{app:quad}\\
\texttt{ur\_ie\_c\_t} & 0.02 & massless neutrinos: $c_t$ & \ref{app:quad}\\
\texttt{ncdm\_ie\_c\_t} & 0.08 & massive neutrinos: $h=c_t\tau$ before $k\tau={}$\texttt{ncdm\_ie\_ktau\_late} & \ref{app:quad}\\
\texttt{ncdm\_ie\_c\_t\_late} & 0.04 & massive neutrinos: $c_t$ after & \ref{app:quad}\\
\texttt{ncdm\_ie\_ktau\_late} & 30 & $k\tau$ of the change of $c_t$ & \ref{app:quad}\\
\multicolumn{4}{l}{\emph{Approximations}}\\
\texttt{photon\_ie\_ssa}, \texttt{ur\_ie\_ssa}, \texttt{ncdm\_ie\_ssa} & 1 & SSAs on (1) or off (0) & \ref{sec:ssa}\\
\texttt{photon\_ie\_ssa\_ktau} & 45 & photons switch when $k\tau\ge{}$this & \ref{sec:ssa}\\
\texttt{photon\_ie\_ssa\_tau\_c\_over\_tau} & 5 & \ldots{} and $1/(\kd\tau)\ge{}$this & \ref{sec:ssa}\\
\texttt{ur\_ie\_ssa\_ktau} & 60 & massless neutrinos switch when $k\tau\ge{}$this & \ref{sec:ssa}\\
\texttt{ncdm\_ie\_ssa\_ktau} & 200 & a momentum bin switches when $k\tau\ge{}$this & \ref{sec:ssa}\\
\texttt{ncdm\_ie\_ssa\_s} & 0.01 & \ldots{} and $aH\epsilon/(kq)\le{}$this & \ref{sec:ssa}\\
\texttt{photon\_ie\_qsa} & 1 & photon QSA on (1) or off (0) & \ref{sec:qsa}\\
\texttt{photon\_ie\_qsa\_epsilon} & $10^{-6}$ & $\epsilon$ of the QSA switch, $e^{-(k/k_D)^2}\le\epsilon$ & \ref{sec:qsa}\\
\end{tabular}
\end{ruledtabular}
\end{table*}

\section{Synchronous gauge}
\label{app:sync}

The calculations can be done in synchronous gauge (as in Refs.~\cite{Kamionkowski:2021njk,Lee:2025classier}) or Newtonian gauge, and our code provides the option to evolve the system in either gauge.  The shears $\sg$ and $\snu$ and the quadrupole $\Pi$ are gauge invariant, and so their integral-equation representations in synchronous and Newtonian gauge are formally equivalent.  Numerically, however, the synchronous-gauge source $(\dot h+6\dot\eta)/2$ grows rapidly at late times, as opposed to the Newtonian-gauge sources  $\dot\phi$ and $\psi$.  The synchronous-gauge integrals thus result in larger numerical error, given the rapidly oscillating kernels, and this becomes more significant at higher $k$.

Therefore, for photons and massless neutrinos, the code uses the Newtonian-gauge integral equations, even for synchronous-gauge runs.  The transformation to Newtonian-gauge variables is accomplished by
\begin{align}
\delta_\gamma^{N}&=\delta_\gamma-4aH\alpha,\qquad \theta_b^{N}=\theta_b+k^2\alpha,\nonumber\\
\psi&=aH\alpha+\dot\alpha,\qquad \dot\phi=\dot\eta-\frac{\dd(aH)}{\dd\tau}\,\alpha-aH\dot\alpha ,
\end{align}
with $\alpha=(\dot h+6\dot\eta)/2k^2$.  For massive neutrinos, we find that the synchronous-gauge errors are far less serious because massive neutrinos constitute a smaller fraction of the total density, and thus have a smaller effect on metric perturbations.  Moreover, the SSA replaces the IE at late times, where the issue is most significant.  We therefore use the synchronous-gauge IEs given in Ref.~\cite{Lee:2025classier} for synchronous-gauge runs.  It may be advisable, however, to use the Newtonian-gauge IEs if the code is generalized to models (e.g., sterile neutrinos \cite{Dodelson:1993je,Shi:1998km,Acero:2008rh,Abazajian:2017tcc,Boyarsky:2018tvu,Vogel:2025aut,Kasai:2025sns} or decaying dark matter \cite{Aoyama:2014tga,FrancoAbellan:2020xnr,Clark:2020miy,Lee:2026ddm}) where warm relics contribute a more significant fraction of the dark matter.

\section{Parameters of \texttt{CLASSIER v2}}
\label{app:params}

The three IEs are on by default. Each can be switched off in the input file by setting \texttt{photon\_ie}, \texttt{ur\_ie} or \texttt{ncdm\_ie} to \texttt{no}. The other new parameters are precision parameters. They are declared in \texttt{include/precisions.h}, can be set in the input file like any precision parameter of \texttt{CLASS}, and act only on the IEs. Table~\ref{tab:params} lists the main ones with their default values. The others set internal details of the schemes, such as the sum of exponentials and the near/far split, and are described in \texttt{precisions.h}.

\bibliography{refs}

\end{document}